\documentclass[11pt,a4paper]{article}
\usepackage{jheppub}
\usepackage[T1]{fontenc}
\usepackage{lmodern}
\usepackage{mathtools,bm,booktabs,microtype,array,placeins}
\DeclareFontFamily{U}{mathx}{}
\DeclareFontShape{U}{mathx}{m}{n}{<-> mathx10}{}
\DeclareSymbolFont{widecheckfont}{U}{mathx}{m}{n}
\DeclareMathAccent{\widecheck}{0}{widecheckfont}{"71}
\usepackage{CJK}
\usepackage{xcolor}
\definecolor{reductiongreen}{RGB}{0,128,64}
\definecolor{oldgray}{RGB}{140,140,140}
\hypersetup{pdftitle={Jumpstarting the symbol bootstrap in planar N=4 super Yang-Mills theory},pdfauthor={Song He, Xuhang Jiang, Jirong Jing, Xiang Li}}
\renewcommand{\afterTocRuleSpace}{\clearpage}
\newcommand{\Fsector}[1]{\mathrm{F}\mspace{-1mu},\mspace{1mu}#1}
\newcommand{\Bsector}[1]{\mathrm{B},\mspace{1mu}#1}

\newcommand{\HF}[1]{\mathcal H_{\mathrm F}^{(#1)}}
\newcommand{\HB}[1]{\mathcal H_{\mathrm B}^{(#1)}}
\newcommand{\MF}[2]{\mathcal M_{\Fsector{#2}}^{(#1)}}
\newcommand{\MB}[2]{\mathcal M_{\Bsector{#2}}^{(#1)}}
\newcommand{\mF}[2]{m_{\Fsector{#2}}^{(#1)}}
\newcommand{\mB}[2]{m_{\Bsector{#2}}^{(#1)}}

\newcommand{\shuffle}{\mathbin{\amalg}}
\newcommand{\asymboot}{\texttt{ASymBoot}}

\title{Jumpstarting the symbol bootstrap in planar $\mathcal N=4$ super Yang--Mills theory}
\author[a,b,c]{Song He\kern.04em(何颂),}
\author[a]{Xuhang Jiang\kern.04em(姜旭航),}
\author[b,a,c]{Jirong Jing\kern.04em(景继荣),}
\author[a,c]{Xiang Li\kern.04em(李想)}

\affiliation[a]{New Cornerstone Laboratory, Institute of Theoretical Physics, Chinese Academy of Sciences, Beijing 100190, China}
\affiliation[b]{School of Fundamental Physics and Mathematical Sciences, Hangzhou Institute for Advanced Study, UCAS, Hangzhou 310024, China}
\affiliation[c]{School of Physical Sciences, UCAS, No.~19A Yuquan Road, Beijing 100049, China}

\emailAdd{songhe@itp.ac.cn}
\emailAdd{phamapku14@gmail.com}
\emailAdd{jingjirong26@mails.ucas.ac.cn}
\emailAdd{lixiang@itp.ac.cn}

\abstract{We develop a symmetry-adapted method for the symbol bootstrap in planar $\mathcal N=4$ super Yang--Mills theory. With this method we obtain unique symbols through \emph{eleven loops} for the six-particle maximally helicity-violating (MHV) and next-to-MHV (NMHV) amplitudes and for the three-particle form factor of the stress-tensor multiplet. By factoring out fixed Clebsch--Gordan tensors, we reduce the recursive construction of forward and backward symbol spaces to linear systems on the multiplicity spaces of irreducible representations. In sewing, we restrict both the unknown coefficients and the equations to the singlet sector from the outset. We derive a character formula for the fraction of candidate sewing coefficients eliminated by symmetry for any split of the total weight. For the hexagon, the symmetry group has order twelve, so the identity contribution to the group average gives a reference reduction of $11/12$. For the $(2L-1)|1$ split, the correction to this value is determined by the trace of a single dihedral reflection on the forward space. The actual reduction exceeds $90\%$ in both helicity sectors at every loop order from three through ten. We construct the hexagon forward spaces through weight nineteen, with the highest-weight space entering all three eleven-loop calculations. Collinear factorization, multi-Regge kinematics and the near-collinear operator product expansion (OPE) fix the MHV and NMHV symbols. For the form factor, we use antipodal duality to construct the ansatz and form-factor constraints alone to fix its coefficients. Through eleven loops, the resulting symbols agree coefficient by coefficient with the antipodal images of the MHV hexagon symbols restricted to the parity-preserving surface, providing a simultaneous test of antipodal duality and the form-factor OPE data.}

\keywords{Scattering Amplitudes, Supersymmetric Gauge Theory}
\begin{document}

\begin{CJK*}{UTF8}{}
    \CJKfamily{gbsn}
    \maketitle
\end{CJK*}

\section{Introduction}
\label{sec:intro}

Scattering amplitudes in planar $\mathcal N=4$ super Yang--Mills theory can be computed analytically at high orders in perturbation theory. They are dual to null polygonal Wilson loops~\cite{Alday:2007hr,Drummond:2007aua,Brandhuber:2007yx,Drummond:2007cf,Drummond:2007bm,Bern:2008ap,Drummond:2008aq,Caron-Huot:2010ryg} and exhibit dual (super)conformal symmetry~\cite{Drummond:2007au,Drummond:2008vq,Brandhuber:2008pf}, which constrains both their kinematic dependence and their analytic structure~\cite{Drummond:2009fd,Korchemsky:2010ut,Drummond:2010qh,Caron-Huot:2011zgw,Caron-Huot:2011dec,Bullimore:2011kg}. At the loop orders studied so far, six- and seven-particle amplitudes are described by multiple polylogarithms~\cite{Goncharov:1998kja,Goncharov:2001iea,Brown:2009qja} whose symbol alphabets~\cite{Goncharov:2010jf,Duhr:2012fh} are associated with the $A_3$ and $E_6$ cluster algebras, respectively~\cite{Golden:2013xva}. At each loop order, these alphabets give a finite-dimensional ansatz for the symbol. Higher orders test whether the analytic constraints on this ansatz remain compatible with independent predictions from physical limits.

The hexagon bootstrap began with the three-loop maximally helicity-violating (MHV) symbol and a systematic description of hexagon functions~\cite{Dixon:2011pw,Dixon:2013eka}. The extended Steinmann relations and cluster adjacency further restricted the space of allowed symbols~\cite{Caron-Huot:2016owq,Drummond:2017ssj,Caron-Huot:2019bsq}. The MHV amplitude was subsequently determined through seven loops and the next-to-MHV (NMHV) amplitude through six loops~\cite{Caron-Huot:2019vjl}. Dixon and Liu obtained the eight-loop MHV amplitude at both the symbol and function levels~\cite{Dixon:2023kop}, using antipodal duality to determine its symbol on the parity-preserving surface $\Delta=0$ from the three-particle form factor~\cite{Dixon:2021tdw,Dixon:2022rse}. Dixon and Dulat have since computed the seven-loop NMHV amplitude~\cite{SevenLoopNMHV}. Our September release contained the MHV hexagon symbols through nine loops~\cite{NineLoopData}. Anthropic reported an independent calculation of the nine-loop MHV amplitude at function level~\cite{AnthropicNineLoops}. Related bootstrap calculations have yielded five-loop heptagon symbols and higher-loop form factors~\cite{He:2025tyv,Dixon:2022xqh,He:2026ddp}.

At higher loop orders, the main challenge is to construct a sufficiently constrained ansatz containing the physical symbol and to solve the resulting linear equations over $\mathbb Q$. For the nine-letter hexagon alphabet, there are $9^{2L}$ unrestricted words at loop order $L$, and storing all their coefficients quickly becomes impractical. Instead, we construct a weight-$(2L-m)$ \emph{forward space} satisfying the first-entry conditions and a weight-$m$ \emph{backward space} satisfying the last-entry conditions. We denote this split of the total weight by $(2L-m)|m$. Both spaces also satisfy integrability and cluster adjacency. Finally, we join them by imposing the same integrability and adjacency conditions on the pair formed by the last entry of the forward symbol and the first entry of the backward symbol. This procedure is called \emph{sewing}~\cite{Dixon:2022rse}.\footnote{Additional constraints can also be imposed at this stage.} The coefficients coupling the two bases form a \emph{sewing matrix}~\cite{Basso:2024hlx}. The same construction appears under different names in earlier bootstrap calculations~\cite{Dixon:2016nkn,He:2025tyv,Basso:2024hlx}.

For the ten-loop MHV hexagon, the $19|1$ split gives $96536\times6=579216$ candidate sewing coefficients, compared with $9^{20}$ unrestricted words. We build each basis recursively by adjoining one letter at a time, a step we call \emph{extending}. The two recursions and the sewing matrix specify the symbol without expanding it into words.
Of the $579216$ coefficients in this example, only $49655$ are needed to parametrize a general singlet. We show how to impose symmetry before assembling the linear systems, reducing the number of unknowns and equations both in the recursions and in sewing.

We choose a symmetry group $G$ of the observable that preserves the forward and backward spaces separately. Each space then decomposes into irreducible representations (irreps) of $G$. For the hexagon, $G=D_3\times\mathbb Z_2$, with $D_3$ permuting the three kinematic variables and $\mathbb Z_2$ acting by parity. Writing $\mathcal H^{(w)}$ for either space at weight $w$, we have
\begin{equation}
    \mathcal H^{(w)}=
    \bigoplus_{\rho\in\{A_1^\pm,A_2^\pm,E^\pm\}}
    \mathcal M_\rho^{(w)}\otimes V_\rho .
    \label{eq:intro-irrep}
\end{equation}
Here $A_1,A_2,E$ are the irreps of $D_3$, and the superscripts $\pm$ denote parity. For each $\rho$, the one- or two-dimensional carrier $V_\rho$ is independent of the weight. A basis of the multiplicity space $\mathcal M_\rho^{(w)}$ labels the copies of $V_\rho$ in $\mathcal H^{(w)}$. In each recurrence block, a fixed Clebsch--Gordan tensor carries the representation indices, leaving only the coefficients on the multiplicity spaces to be determined.

To illustrate how symmetry reduces the linear systems, consider the construction of $\mathcal M_{A_1^+}^{(w)}$ by extending the weight-$(w-1)$ forward space by one letter. The hexagon alphabet is decomposed as $2A_1^+\oplus 2E^+\oplus A_1^-\oplus E^-$. A pair of irreps, one from the forward space and one from the alphabet, contributes unknowns to the linear system for $\mathcal M_{A_1^+}^{(w)}$ only if their tensor product contains $A_1^+$. For example, $E^+\otimes E^+$ contains one copy of $A_1^+$, so the fixed Clebsch--Gordan tensor leaves one unknown coefficient for each pair of $E^+$ copies. The products $E^+\otimes E^-$ and $A_1^+\otimes E^+$ contribute none. This selection rule reduces the number of unknowns. Symmetry also reduces the number of equations: since the constraint map commutes with $G$, only singlet equations can constrain these unknowns. The same argument applies to every output irrep, so we can solve the forward and backward recursions separately in each sector (Sec.~\ref{sec:irreps}).

In sewing, the full hexagon amplitude must transform as the parity-even singlet $A_1^+$. For NMHV, this statement applies to the coefficient functions together with their $R$-invariant prefactors. We therefore assemble only the singlet candidates and equations. Different pairs of irreps can contribute to the same singlet equation, so we solve for their coefficients together (Sec.~\ref{sec:sewing}).

The whole method is implemented in \asymboot{} (Automated Symbol Bootstrap). The code uses \texttt{SparseRREF} for exact sparse linear algebra~\cite{sparserref}. The \nolinkurl{Amplitude-Lab/symbology} repository contains an earlier version of \asymboot{}~\cite{ASymBoot}.

We construct the hexagon forward spaces through weight nineteen (Table~\ref{tab:forward-dimensions}) and the MHV and NMHV backward spaces through weight ten (Table~\ref{tab:backward-dimensions}).
The characters of the forward and backward spaces determine how many sewing coefficients survive the singlet projection for any split of the weight (Sec.~\ref{sec:singlet-candidates}).
For the hexagon, the identity term in the group average gives $1/12$ of the full candidate count. For $(2L-1)|1$ sewing the only correction is proportional to the trace of a reflection on the forward space.
The projection eliminates more than $90\%$ of the candidates in both helicity sectors at every loop order from three through ten.

The sewn spaces already satisfy the first- and last-entry conditions, integrability, cluster adjacency and symmetry.
Collinear factorization, multi-Regge kinematics (MRK) and the near-collinear operator product expansion (OPE)~\cite{Caron-Huot:2019vjl,Basso:2014pla,Basso:2013vsa,Basso:2013aha,Basso:2014koa} then fix the remaining coefficients.
Within this ansatz we determine the six-particle MHV and NMHV symbols uniquely through eleven loops. At eleven loops we use $19|3$ sewing in both helicity sectors.
Table~\ref{tab:physical-determination} gives the successive parameter counts through eleven loops. The candidate counts shown for $(2L-1)|1$ extend through ten loops.

\begin{table}[!htbp]
    \centering\small
    \setlength{\tabcolsep}{4pt}
    \begin{tabular}{lrrrrrrrr}
        \toprule
        & & \multicolumn{3}{c}{$(2L-1)|1$ sewing candidates}
        & \multicolumn{4}{c}{$D_3$-invariant ansatz} \\
        \cmidrule(lr){3-5}\cmidrule(lr){6-9}
        Sector & $L$
        & \textcolor{oldgray}{Full}
        & $D_3$-invariant
        & \textcolor{reductiongreen}{Reduction}
        & Sewn & Collinear & MRK & OPE \\
        \midrule
        MHV & 1 & \textcolor{oldgray}{$18$} & $2$ & \textcolor{reductiongreen}{$88.89\%$} & $1$ & 0 & 0 & 0 \\
        & 2 & \textcolor{oldgray}{$78$} & $8$ & \textcolor{reductiongreen}{$89.74\%$} & $3$ & 0 & 0 & 0 \\
        & 3 & \textcolor{oldgray}{$306$} & $29$ & \textcolor{reductiongreen}{$90.52\%$} & $9$ & 1 & 0 & 0 \\
        & 4 & \textcolor{oldgray}{$1104$} & $100$ & \textcolor{reductiongreen}{$90.94\%$} & $25$ & 2 & 0 & 0 \\
        & 5 & \textcolor{oldgray}{$3678$} & $325$ & \textcolor{reductiongreen}{$91.16\%$} & $71$ & 6 & 0 & 0 \\
        & 6 & \textcolor{oldgray}{$11322$} & $985$ & \textcolor{reductiongreen}{$91.30\%$} & $197$ & 14 & 2 & 0 \\
        & 7 & \textcolor{oldgray}{$32586$} & $2811$ & \textcolor{reductiongreen}{$91.37\%$} & $522$ & 31 & 4 & 0 \\
        & 8 & \textcolor{oldgray}{$88722$} & $7620$ & \textcolor{reductiongreen}{$91.41\%$} & $1339$ & 109 & 13 & 0 \\
        & 9 & \textcolor{oldgray}{$230832$} & $19790$ & \textcolor{reductiongreen}{$91.43\%$} & $3354$ & 407 & 40 & 0 \\
        & 10 & \textcolor{oldgray}{$579216$} & $49655$ & \textcolor{reductiongreen}{$91.43\%$} & $8226$ & 1237 & 106 & 0 \\
        & 11 & & & & $19939$ & 3357 & 631 & 0 \\
        \midrule
        NMHV & 1 & \textcolor{oldgray}{$54$} & $5$ & \textcolor{reductiongreen}{$90.74\%$} & $1$ & 0 & 0 & 0 \\
        & 2 & \textcolor{oldgray}{$234$} & $21$ & \textcolor{reductiongreen}{$91.03\%$} & $2$ & 0 & 0 & 0 \\
        & 3 & \textcolor{oldgray}{$918$} & $80$ & \textcolor{reductiongreen}{$91.29\%$} & $4$ & 1 & 0 & 0 \\
        & 4 & \textcolor{oldgray}{$3312$} & $284$ & \textcolor{reductiongreen}{$91.43\%$} & $12$ & 4 & 0 & 0 \\
        & 5 & \textcolor{oldgray}{$11034$} & $938$ & \textcolor{reductiongreen}{$91.50\%$} & $31$ & 10 & 0 & 0 \\
        & 6 & \textcolor{oldgray}{$33966$} & $2872$ & \textcolor{reductiongreen}{$91.54\%$} & $82$ & 21 & 0 & 0 \\
        & 7 & \textcolor{oldgray}{$97758$} & $8242$ & \textcolor{reductiongreen}{$91.57\%$} & $212$ & 47 & 0 & 0 \\
        & 8 & \textcolor{oldgray}{$266166$} & $22407$ & \textcolor{reductiongreen}{$91.58\%$} & $519$ & 105 & 0 & 0 \\
        & 9 & \textcolor{oldgray}{$692496$} & $58262$ & \textcolor{reductiongreen}{$91.59\%$} & $1222$ & 252 & 1 & 0 \\
        & 10 & \textcolor{oldgray}{$1737648$} & $146191$ & \textcolor{reductiongreen}{$91.59\%$} & $2784$ & 663 & 10 & 0 \\
        & 11 & & & & $6124$ & 1719 & 46 & 0 \\
        \bottomrule
    \end{tabular}
    \caption{Six-particle symbol determination through eleven loops.
        For both sectors, candidate counts refer to the $(2L-1)|1$ split,
        using the last-entry seeds of \eqref{eq:backward-seeds}.
        At eleven loops we used the $19|3$ split and therefore omit the single-last-entry candidate counts.
        The full counts (gray) are the dimensions of the full product spaces,
        while the $D_3$-invariant counts are restricted to parity-even $D_3$ singlets.
        They are $\dim\HF{2L-1}\dim\HB{1}$ and
        $\sum_\rho\mF{2L-1}{\rho}\mB{1}{\rho}$, respectively.
        The reduction (green) is the percentage decrease relative to the full count.
        The four columns grouped under $D_3$-invariant ansatz describe the invariant
        physical ansatz, including the supersymmetric prefactors for NMHV.
        The sewn column counts independent homogeneous directions after
        imposing the first- and last-entry conditions, integrability, cluster adjacency and symmetry.
        Later columns give the affine freedom after cumulative physical
        constraints; zero means that no parameters remain.
        The physical inputs are described in Sec.~\ref{sec:physics}.}
    \label{tab:physical-determination}
\end{table}

We also determine the symbol of the three-particle form factor of the stress-tensor multiplet through eleven loops. We construct the ansatz from the antipodal image of the entire space of sewn MHV hexagon symbols and fix its coefficients using form-factor constraints alone. At eleven loops, reversal maps the $19|3$ split to $3|19$, so the same weight-nineteen hexagon space enters all three calculations. At each loop order, the form-factor symbol agrees coefficient by coefficient with the antipodal image of the physical MHV hexagon symbol on $\Delta=0$.

The Zenodo data set~\cite{he_2026_23065128} contains the MHV and NMHV hexagon symbols through ten loops. We plan to release the three-particle form-factor symbols through the same order on Zenodo. The eleven-loop symbols for all three quantities are available upon request. We leave the determination of the corresponding functions and the study of their physical properties to forthcoming work with collaborators~\cite{JointWork}.

After reviewing the symbol bootstrap in Sec.~\ref{sec:setup}, we describe the symmetry-adapted recursions in Sec.~\ref{sec:construction} and derive the sewing equations and candidate counts in Sec.~\ref{sec:sewing}. Sections~\ref{sec:physics} and~\ref{sec:form-factors} treat the six-particle amplitudes and the three-particle form factor, respectively. We discuss extensions in Sec.~\ref{sec:conclusions}. The appendices give conventions, examples and computational benchmarks.
\FloatBarrier

\section{Review of the symbol bootstrap}
\label{sec:setup}

The first- and last-entry conditions specify the starting spaces for the forward and backward recursions. Integrability and cluster adjacency constrain successive entries, while the symmetries of the observable act on the entire symbol. We review these conditions and specialize them to six-particle amplitudes.

\subsection{Symbols and alphabets}
\label{sec:symbols}

We consider multiple polylogarithms (MPLs), iterated integrals of logarithmic differential forms drawn from a known finite {\it symbol alphabet} $\mathcal L$. Their weight counts the number of integrations. In planar $\mathcal N=4$ SYM, pure $L$-loop coefficient functions usually have uniform weight $2L$. For a pure weight-$w$ function $f^{(w)}$, its differential takes the form
\begin{equation}
    \mathrm df^{(w)}=f^{(w-1)}_\alpha\,\mathrm d\log\phi_\alpha .
    \label{eq:differential}
\end{equation}
The $f^{(w-1)}_\alpha$ are lower-weight pure functions, and $\phi_\alpha$ are the \emph{symbol letters}. We sum over repeated coordinate indices.
Iterating \eqref{eq:differential} defines the symbol \cite{Goncharov:2010jf,Duhr:2011zq,Duhr:2012fh}:
\begin{equation}
    \mathcal S[f^{(w)}]
    =\mathcal S[f^{(w-1)}_\alpha]\otimes[\phi_\alpha],
    \qquad \mathcal S[\log\phi]=[\phi].
    \label{eq:symbol-recursion}
\end{equation}
In particular, the symbol is a rational linear combination of ordered words,
\begin{equation}
    S:=\mathcal S[f^{(w)}]
    =\sum_{\alpha_1,\ldots,\alpha_w}
    S_{\alpha_1\cdots\alpha_w}
    [\phi_{\alpha_1},\ldots,\phi_{\alpha_w}],
    \qquad S_{\alpha_1\cdots\alpha_w}\in\mathbb Q .
    \label{eq:symbol-expansion}
\end{equation}
We write $[\phi_{\alpha_1},\ldots,\phi_{\alpha_w}]$ for
$[\phi_{\alpha_1}]\otimes\cdots\otimes[\phi_{\alpha_w}]$.
Each $\alpha_j$ specifies the letter in the $j$th slot; $S_{\alpha_1\cdots\alpha_w}$ is the coefficient of that word.
We use $\mathcal L$ for both the alphabet and the rational span of its logarithmic letters $[\phi_\alpha]$. For example,
\begin{equation}
    \mathcal S[\operatorname{Li}_2(x)]=-[1-x,x],\qquad
    \mathcal S[\log x\log y]=[x,y]+[y,x].
    \label{eq:symbol-examples}
\end{equation}
In each slot, $[xy]=[x]+[y]$ and $[c\phi_\alpha]=[\phi_\alpha]$ for any nonzero constant $c$, since $\mathrm d\log(c\phi_\alpha)=\mathrm d\log\phi_\alpha$.
More generally, multiplication of functions gives the shuffle product,
$\mathcal S[f_1f_2]=\mathcal S[f_1]\shuffle\mathcal S[f_2]$: the sum over interleavings that preserve the order within each factor. For example,
\begin{equation*}
    \mathcal S[\operatorname{Li}_2(x)\log y]=\mathcal S[\operatorname{Li}_2(x)]\shuffle\mathcal S[\log y]=-[y,1-x,x]-[1-x,y,x]-[1-x,x,y].
\end{equation*}
This should be distinguished from concatenating two words, as in the sewing construction.

In~\eqref{eq:symbol-recursion} the last entry records the first differential. The first entry determines the possible discontinuities.
The weight-$n$ symbol is insensitive to additive constants and to products of positive-weight periods with functions of lower weight. To describe the information retained by the symbol, consider the weight decomposition of the \emph{coproduct}~\cite{Goncharov:2005sla,Brown:2011ik,Duhr:2012fh} on a space $\mathcal H^{(n)}$ of weight-$n$ MPLs,
\begin{equation}
    \Delta=\bigoplus_{p+q=n}\Delta_{p,q}, \quad \Delta_{p,q}: \mathcal{H}^{(n)}\to\mathcal{H}^{(p)}\otimes\mathcal{H}^{(q)}.
    \label{eq:coproduct}
\end{equation}
The maximally iterated component $\Delta_{1,\ldots,1}$ gives the symbol. When we refer to a component $\Delta_{h,k}$ with $h+k=2L$, we retain only the symbols of its two factors.
This amounts to grouping the first $h$ and the last $k$ entries of a weight-$2L$ symbol, precisely the split used in sewing.
Recovering the full functions requires additional information.

\subsection{Constraints and the bootstrap ansatz}
\label{sec:constraints}

A general tensor in $\mathcal L^{\otimes w}$ need not be the symbol of an MPL. Commutativity of successive differentials requires \emph{integrability} conditions,
\begin{equation}
    S_{\alpha_1\cdots\alpha_j\alpha_{j+1}\cdots\alpha_w}
    \mathrm d\log\phi_{\alpha_j}\wedge\mathrm d\log\phi_{\alpha_{j+1}}=0,
    \, j=1,\ldots,w-1,
    \label{eq:integrability}
\end{equation}
where the two adjacent letter indices are summed and the others are fixed. Expressing the two-forms in an independent basis turns this condition into rational linear equations on the word coefficients. Cluster adjacency gives further linear relations. For example, if letters $a$ and $b$ cannot be adjacent in either order, then $S_{\alpha_1\cdots\alpha_w}=0$ whenever $(\alpha_j,\alpha_{j+1})=(a,b)$ or $(b,a)$.
Integrability and cluster adjacency impose conditions on two adjacent symbol slots, which we call two-slot conditions. Choose a basis of independent relations and encode them in a rank-3 condition tensor $\mathcal D_{\alpha\beta q}$:
\begin{equation}
    S_{\alpha_1\cdots\alpha_j\alpha_{j+1}\cdots\alpha_w}
    \mathcal D_{\alpha_j\alpha_{j+1}q}=0,
    \qquad j=1,\ldots,w-1.
    \label{eq:local-constraint}
\end{equation}
The index $q$ labels the independent equations. Viewing $\mathcal D_{\alpha\beta q}$ as a matrix with rows indexed by $q$ and columns by $(\alpha,\beta)$, we obtain the map $\mathcal D:\mathcal L\otimes\mathcal L\to\mathcal Q$, where $\mathcal Q=\operatorname{im}\mathcal D$ is the \emph{equation space}. Changing the equation basis leaves the kernel unchanged.

The first entries encode the allowed physical branch cuts. The last entries constrain the differential and can be correlated with supersymmetric prefactors. These conditions supply the seeds for the forward and backward recursions, respectively.

A finite group $G$ acting on the alphabet and on any prefactors acts on the full symbol. We require this action to preserve the first- and last-entry conditions, integrability and cluster adjacency. Each recursion then retains all allowed irrep sectors. In sewing, we use Clebsch--Gordan maps to form invariant combinations of the forward and backward spaces.

Finally, let $S^I$ be a basis of the invariant symbols satisfying these conditions at the desired weight. The ansatz for the physical symbol is
\begin{equation}
    S_{\rm ansatz}=c_I S^I,\qquad c_I\in\mathbb Q.
    \label{eq:bootstrap-ansatz}
\end{equation}
The \emph{basis coefficients} $c_I$ are distinct from the individual word coefficients $S_{\alpha_1\cdots\alpha_w}$. Sections~\ref{sec:construction} and~\ref{sec:sewing} describe how to construct the basis $S^I$. Physical limits then give linear equations for the $c_I$ (Sec.~\ref{sec:physics}).

\subsection{Six-particle kinematics and constraints}
\label{sec:kinematics}

For color-ordered six-particle amplitudes in planar $\mathcal N=4$ super Yang--Mills theory, the dual coordinates satisfy $p_i=x_i-x_{i+1}$ and $x_{i+6}=x_i$, with $p_i^2=0$. After removal of the universal infrared singularities, dual conformal symmetry restricts the kinematic dependence of the pure coefficient functions to the three cross ratios
\begin{equation}
    u=\frac{x_{13}^2x_{46}^2}{x_{14}^2x_{36}^2},\qquad
    v=\frac{x_{24}^2x_{51}^2}{x_{25}^2x_{41}^2},\qquad
    w=\frac{x_{35}^2x_{62}^2}{x_{36}^2x_{52}^2},
    \qquad x_{ij}=x_i-x_j .
    \label{eq:cross-ratios}
\end{equation}
Nontrivial dual conformal cross ratios first arise at six points~\cite{Drummond:2007bm,Bern:2008ap,Drummond:2008vq}.
The six-particle symbols are built from the nine-letter hexagon alphabet. We adopt the logarithmic basis of Ref.~\cite{Caron-Huot:2019bsq},
\begin{equation}
    \mathcal L_{\rm hex}=
    \{a,b,c,m_u,m_v,m_w,y_u,y_v,y_w\},
    \qquad
    a=\frac{u}{vw},\quad m_u=\frac{1-u}{u}, \quad y_u=\frac{u-z_+}{u-z_-}
    \label{eq:alphabet}
\end{equation}
with cyclic images defining $b,c,m_v,m_w,y_v,y_w$, where $z_{\pm}$ are given by 
\begin{equation}
\begin{gathered}
    z_\pm=\frac{-1+u+v+w\pm\sqrt\Delta}{2},\qquad
    \Delta=(1-u-v-w)^2-4uvw.
\end{gathered}
    \label{eq:y-letters}
\end{equation}
Parity changes the sign of $\sqrt\Delta$, so that $y_i\mapsto y_i^{-1}$. The six rational letters are parity even and the three logarithmic $y$ letters are parity odd.
The nine letters span the same logarithmic space (Sec.~\ref{sec:symbols}) as
$\{u,v,w,1-u,1-v,1-w,y_u,y_v,y_w\}$. The hexagon alphabet is associated with the $A_3$ cluster algebra of $\operatorname{Gr}(4,6)$~\cite{Dixon:2013eka,Golden:2013xva}.

We use the BDS-like normalized amplitudes $\mathcal E_{6,0}$ and $\mathcal E_{6,1}$ for MHV and NMHV, respectively, with normalization details given in Appendix~\ref{app:normalization}. The MHV amplitude is a pure function, while the NMHV amplitude is a sum of pure functions multiplied by rational supersymmetric prefactors. Denote by $R_i$ the five-bracket omitting leg $i$ from the six external legs. These prefactors obey
\begin{equation}
    R_1-R_2+R_3-R_4+R_5-R_6=0.
    \label{eq:R-relation}
\end{equation}
Thus there are five independent prefactors. A standard decomposition is \cite{Dixon:2014iba,Dixon:2015iva,Caron-Huot:2019vjl}
\begin{equation}
\begin{split}
    \mathcal E_{6,1}={}&\frac12\big[
    (R_1+R_4)E(u,v,w)+(R_2+R_5)E(v,w,u)
    +(R_3+R_6)E(w,u,v)\\[-2pt]
    &\hspace{9mm}+(R_1-R_4)\widetilde E(u,v,w)
    -(R_2-R_5)\widetilde E(v,w,u)
    +(R_3-R_6)\widetilde E(w,u,v)\big].
\end{split}
    \label{eq:nmhv-decomposition}
\end{equation}
The functions $E$ and $\widetilde E$ are parity even and parity odd, respectively. We choose the cyclic sum of $\widetilde E$ to vanish (Appendix~\ref{app:normalization}) and retain the action of the symmetry group on the prefactors throughout the bootstrap.

The first-entry space is spanned by $[u],[v],[w]$ or, equivalently, by $[a],[b],[c]$.
The $\bar Q$ equation constrains last entries \cite{Caron-Huot:2011dec}. For MHV the allowed last-letter span is
\begin{equation}
    \operatorname{span}\{[m_u],[m_v],[m_w],[y_u],[y_v],[y_w]\}.
    \label{eq:mhv-last}
\end{equation}
For NMHV, the $\bar Q$ equation constrains combinations of last letters and $R$-invariants in \eqref{eq:nmhv-decomposition}~\cite{Dixon:2015iva,Caron-Huot:2019vjl}. These combinations provide the seed for backward recursion. Explicit generators are given in Appendix~\ref{app:terminal}. Multiple-last-entry data can be used when available, in addition to the single-last-entry conditions \cite{Dixon:2023kop,Basso:2024hlx}.

In the BDS-like normalization, extended Steinmann relations forbid two distinct letters from $\{a,b,c\}$ in adjacent slots~\cite{Caron-Huot:2016owq,Caron-Huot:2019bsq}. Cluster adjacency requires neighboring cluster coordinates to occur in a common cluster \cite{Drummond:2017ssj}. Together, integrability and cluster adjacency give $\dim\mathcal Q=41$, with explicit relations presented in Appendix~\ref{app:local}.

The complete amplitude is invariant under the parity$\times$dihedral group $G=D_3\times\mathbb Z_2^{\rm parity}$, with $D_3$ permuting the three kinematic labels and parity acting on the sign of $\sqrt{\Delta}$. For NMHV this action includes the $R$-invariants in~\eqref{eq:nmhv-decomposition}. We decompose both the letter space $\mathcal L_{\rm hex}$ and the equation space $\mathcal Q$ into irreps of $G$. Appendix~\ref{app:CG} gives the representation matrices and Clebsch--Gordan (CG) maps. Collinear, multi-Regge and OPE data then determine the coefficients in~\eqref{eq:bootstrap-ansatz}~\cite{Caron-Huot:2019vjl,Basso:2014pla,Basso:2013vsa,Basso:2013aha,Basso:2014koa}.

\section{Symmetry-adapted recursive construction}
\label{sec:construction}

Forward and backward spaces can be constructed recursively by expanding a weight-$w$ basis in a weight-$(w-1)$ basis and one additional letter \cite{Dixon:2016nkn,He:2025tyv}. We first recall this construction, then use parity$\times$dihedral symmetry to carry out the recursion directly on irrep multiplicities.

\subsection{Recursive construction from first entries}
\label{sec:forward}
\label{sec:spaces}

Let $\HF{w}\subset\mathcal L^{\otimes w}$ be the space satisfying the supplied first-entry condition and all $\mathcal D$-conditions~\eqref{eq:local-constraint}. Write
$n_{\mathrm F}^{(w)}=\dim\HF{w}$ and choose basis symbols $S_{\mathrm F}^{i_w}$, with $i_w=1,\ldots,n_{\mathrm F}^{(w)}$. In this subsection we suppress the F label on the symbols. The superscript $i_w$ labels a basis element, whose word coefficients are the components of the tensor $S^{i_w}_{\alpha_1\cdots\alpha_w}$ defined as in \eqref{eq:symbol-expansion}.

The first-entry condition fixes $\HF{1}\subset\mathcal L$. For the hexagon example this seed is
\begin{equation}
    \HF{1}=\operatorname{span}\{[a],[b],[c]\}.
    \label{eq:forward-seed}
\end{equation}
For $w>1$, expanding a basis symbol in its last letter defines the forward expansion coefficients $F^{(w)}$:
\begin{equation}
    S^{i_w}_{\alpha_1\cdots\alpha_w}
    =S^{i_{w-1}}_{\alpha_1\cdots\alpha_{w-1}}
    F^{(w)}_{i_{w-1},\alpha_w,i_w}.
    \label{eq:F-definition}
\end{equation}
The three indices of $F^{(w)}$ label the weight-$(w-1)$ basis, the added letter and the weight-$w$ basis, respectively. In coproduct language these coefficients describe the $(w-1,1)$ component. They give an embedding
$F^{(w)}:\HF{w}\hookrightarrow\HF{w-1}\otimes\mathcal L$.

At weight one, $F^{(1)}_{\alpha,i_1}$ embeds the supplied first-entry basis into the alphabet; the hexagon seed has three elements. Repeated use of \eqref{eq:F-definition} gives
\begin{equation}
    S^{i_w}_{\alpha_1\cdots\alpha_w}
    =F^{(1)}_{\alpha_1,i_1}F^{(2)}_{i_1,\alpha_2,i_2}
    \cdots F^{(w)}_{i_{w-1},\alpha_w,i_w}.
    \label{eq:F-chain}
\end{equation}
Thus a chain of rank-three tensors specifies the entire basis. It also gives any requested word coefficient by contraction, without expanding the other words. For the initial step we set $\HF{0}=\mathbb Q$ and suppress its unique basis index in $F^{(1)}$.

To construct $F^{(w)}$, begin with all candidates in $\HF{w-1}\otimes\mathcal L$. Their first entry and their first $w-2$ adjacent pairs already satisfy the required relations. Only the newly formed last pair remains. Substituting \eqref{eq:F-definition} twice into \eqref{eq:local-constraint} and using the independence of the weight-$(w-2)$ forward basis symbols gives
\begin{equation}
    F^{(w-1)}_{i_{w-2},\alpha,i_{w-1}}
    F^{(w)}_{i_{w-1},\beta,i_w}
    \mathcal D_{\alpha\beta q}=0.
    \label{eq:F-equation}
\end{equation}
At this step $F^{(w-1)}$ and $\mathcal D$ are known. Contracting them over $\alpha$ gives a constraint matrix whose rows are labeled by $(i_{w-2},q)$ and columns by $(i_{w-1},\beta)$. Each vector in a basis of the kernel supplies the coefficients of one new basis symbol. Thus
\begin{equation}
    F^{(w)}=\mathop{\ker}_{(i_{w-1},\beta)}
    \left[F^{(w-1)}_{i_{w-2},\alpha,i_{w-1}}
    \mathcal D_{\alpha\beta q}\right].
    \label{eq:F-kernel}
\end{equation}
Here and below, $\ker$ in a tensor expression denotes a matrix whose columns form a basis of the kernel, reshaped to the indicated coefficient indices. In \eqref{eq:F-kernel}, its rows carry $(i_{w-1},\beta)$ and its columns carry $i_w$. Splitting the row index gives the three-index tensor $F^{(w)}_{i_{w-1},\beta,i_w}$, ready for the next recursion step.

\paragraph{Example: from weight one to weight two.} In the alphabet order of \eqref{eq:alphabet}, the seed $([a],[b],[c])$ is embedded by the $9\times3$ matrix
\begin{equation}
    F^{(1)}_{\alpha,i_1}=
    \left(\begin{matrix}
        1 & 0 & 0 & 0 & 0 & 0 & 0 & 0 & 0 \\
        0 & 1 & 0 & 0 & 0 & 0 & 0 & 0 & 0 \\
        0 & 0 & 1 & 0 & 0 & 0 & 0 & 0 & 0
    \end{matrix}\right)^{T},
\end{equation}
where the columns are labeled by $i_1$ and the rows by $\alpha$. At weight two there are $3\times9=27$ candidates. The condition tensor $\mathcal D_{\alpha\beta q}$ has dimensions $(9,9,41)$ and is given in Appendix~\ref{app:local}. Contracting it with the seed gives the $41\times27$ constraint matrix
\begin{equation}
    F^{(1)}_{\alpha,i_1}\mathcal D_{\alpha\beta q}.
\end{equation}
Its kernel has dimension six. Placing a basis of kernel vectors in columns gives a $27\times6$ matrix; splitting its row index $(i_1,\beta)$ yields $F^{(2)}_{i_1,\beta,i_2}$ with dimensions $(3,9,6)$. The corresponding symbols are $S^{i_2}_{\alpha\beta}=F^{(1)}_{\alpha,i_1}F^{(2)}_{i_1,\beta,i_2}$. A convenient choice of basis is~\cite{Caron-Huot:2019bsq}
\begin{equation}
\begin{aligned}
    S^1&=[a,a],&
    S^2&=[b,b],&
    S^3&=[c,c],\\
    S^4&=[b,m_u]+[c,m_u],&
    S^5&=[c,m_v]+[a,m_v],&
    S^6&=[a,m_w]+[b,m_w].
\end{aligned}
    \label{eq:weight-two-basis}
\end{equation}
In the next subsection we repeat this construction in a symmetry-adapted basis of the same six-dimensional space.

\subsection{Recursive construction in irrep multiplicity spaces}
\label{sec:irreps}

The parity$\times$dihedral symmetry group $G$ preserves the forward space $\HF{w}$ and the letter space $\mathcal L$, so both spaces carry natural representations of $G$. We denote the carrier space of an irrep $\rho$ by $V_\rho$ and its action by $\rho(g)$. The forward space $\HF{w}$ and the letter space $\mathcal L$ can then be decomposed into irreps of $G$ as
\begin{equation}
    \HF{w}=\bigoplus_\rho\MF{w}{\rho}\otimes V_\rho,
    \qquad
    \mathcal L=\bigoplus_\sigma\Lambda_\sigma\otimes V_\sigma .
    \label{eq:irrep-decomposition}
\end{equation}
Here $\MF{w}{\rho}$ and $\Lambda_\sigma$ are multiplicity spaces: each basis vector in them labels one copy of the corresponding irrep. Thus $\mF{w}{\rho}=\dim\MF{w}{\rho}$ counts the copies of $\rho$ at weight $w$, while the alphabet multiplicities are fixed.

For the hexagon, $G=D_3\times\mathbb Z_2^{\rm parity}$ has six irreps $A_1^\pm,A_2^\pm,E^\pm$, with dimensions $1,1,2$ in each parity sector. The alphabet and first-entry seed decompose as
\begin{equation}
    \mathcal L_{\rm hex}=2A_1^+\oplus2E^+\oplus A_1^-\oplus E^-,
    \qquad \HF{1}=A_1^+\oplus E^+.
    \label{eq:hexagon-seed-decomposition}
\end{equation}
For the three first entries, $[a]+[b]+[c]$ is the singlet, and the differences $[a]-2[b]+[c]$ and $[a]-[c]$ form the doublet.

Tensor products enter at every step of the symbol bootstrap: appending a letter forms $\HF{w-1}\otimes\mathcal L$, and the condition tensor $\mathcal{D}$ acts on $\mathcal L\otimes\mathcal L$. In irrep bases, these operations reduce to tensor products of irreps, which in turn decompose into direct sums. For example, $E^-\otimes E^-=A_1^+\oplus A_2^+\oplus E^+$.
The CG embeddings include each summand in the tensor product, and the dual projections extract its components. They satisfy
\begin{equation}
    C^\rho_{\sigma,\lambda}:V_\rho\hookrightarrow V_\sigma\otimes V_\lambda,
    \qquad
    (C^\rho_{\sigma,\lambda})^\vee:V_\sigma\otimes V_\lambda\twoheadrightarrow V_\rho,
    \qquad
    (C^\rho_{\sigma,\lambda})^\vee C^{\rho^{\prime}}_{\sigma,\lambda}=\delta_{\rho\rho^{\prime}}\mathbf1_\rho.
    \label{eq:CG-definition}
\end{equation}
Here $\mathbf1_\rho=\mathrm{id}_{V_\rho}$. The dual projections are defined by the inverse of the complete CG decomposition. The remaining fusion rules, explicit CG tensors and normalization conventions are given in Appendix~\ref{app:CG}.

\begin{figure}[!htbp]
    \centering
    \includegraphics[width=0.97\linewidth]{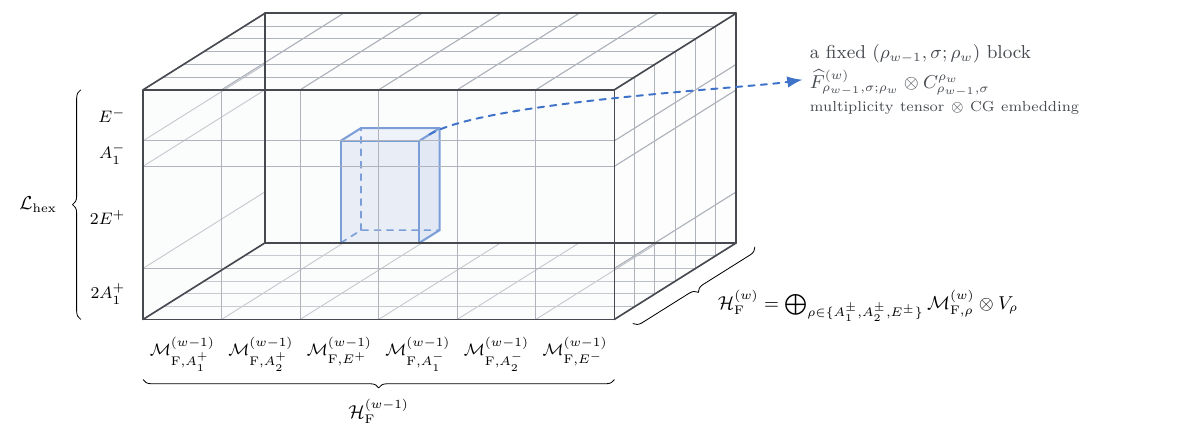}
    \caption{Irrep blocks of the forward coproduct $F^{(w)}$ for the hexagon. The three directions correspond to $\HF{w-1}$, $\mathcal L_{\rm hex}$ and $\HF{w}$. An allowed block decomposes as in \eqref{eq:F-block-decomposition}: the multiplicity coefficients $\widehat F^{(w)}_{\rho_{w-1},\sigma;\rho_w}$ are determined recursively, while $C^{\rho_w}_{\rho_{w-1},\sigma}$ is fixed.}
    \label{fig:method}
\end{figure}

Consider the forward coproduct $F^{(w)}:\HF{w}\hookrightarrow\HF{w-1}\otimes\mathcal L$. In an irrep basis, a block labeled by the old-basis irrep $\rho_{w-1}$, letter irrep $\sigma$, and new-basis irrep $\rho_w$ has the form $V_{\rho_w}\to V_{\rho_{w-1}}\otimes V_\sigma$. For the hexagon symmetry group, each irrep occurs at most once in the tensor product of two irreps. Since $F^{(w)}$ intertwines the parity$\times$dihedral action, each allowed block at fixed copy indices is proportional to the corresponding CG embedding, as illustrated in Fig.~\ref{fig:method}:
\begin{equation}
    F^{(w)}
    =\left[
    \widehat F^{(w)}_{\rho_{w-1},\sigma;\rho_w}
    \otimes C^{\rho_w}_{\rho_{w-1},\sigma}
    \right]_{(\rho_{w-1},\sigma),\rho_w}.
    \label{eq:F-block-decomposition}
\end{equation}
The outer subscripts label block rows and columns. Symmetry fixes the carrier dependence through the CG map $C^{\rho_w}_{\rho_{w-1},\sigma}$. We therefore need only solve for and store the smaller tensor $\widehat F$ of multiplicity coefficients. A block can be nonzero only if $\rho_w$ occurs in $\rho_{w-1}\otimes\sigma$. We omit all other blocks before assembling the linear systems.
For simplicity, we suppress the irrep copy indices; the full expressions are given in Appendix~\ref{app:forward-coordinates}.

The condition tensor $\mathcal D$ admits a similar block decomposition. The constraints it encodes respect parity$\times$dihedral symmetry, which induces an action on the equation space $\mathcal Q$ and makes $\mathcal D:\mathcal L\otimes\mathcal L\to\mathcal Q$ an intertwiner. Writing
\begin{equation}
    \mathcal Q=\bigoplus_\kappa Q_\kappa\otimes V_\kappa,
    \label{eq:Q-decomposition}
\end{equation}
where $Q_\kappa$ is the multiplicity space, we find that each block takes the form
\begin{equation}
    \mathcal D=\widehat{\mathcal D}_{\lambda,\sigma;\kappa}
    \otimes(C^\kappa_{\lambda,\sigma})^\vee.
    \label{eq:D-local-decomposition}
\end{equation}
The same block decomposition of $\mathcal D$ applies to both recursions and to sewing. For integrable hexagon symbols satisfying the first-entry condition, extended Steinmann relations are equivalent to cluster adjacency. A proof will be given in Ref.~\cite{ESCAEquivalence}. This allows us to use a smaller set of constraints in the forward recursion. See Appendices~\ref{app:local} and~\ref{app:input-files} for details.

Substituting the decompositions \eqref{eq:F-block-decomposition} and \eqref{eq:D-local-decomposition} into \eqref{eq:F-equation} yields
\begin{equation}
\begin{aligned}
    0={}&\sum_{\rho_{w-1},\lambda,\sigma}
    \widehat F^{(w-1)}_{\rho_{w-2},\lambda;\rho_{w-1}}
    \widehat F^{(w)}_{\rho_{w-1},\sigma;\rho_w}
    \widehat{\mathcal D}_{\lambda,\sigma;\kappa}\\
    &\times\underbrace{(\mathbf1_{\rho_{w-2}}\otimes(C^\kappa_{\lambda,\sigma})^\vee)
        (C^{\rho_{w-1}}_{\rho_{w-2},\lambda}\otimes\mathbf1_\sigma)
        C^{\rho_w}_{\rho_{w-1},\sigma}}_{\text{CG contraction}}.
\end{aligned}
    \label{eq:F-substituted}
\end{equation}
The CG contraction compares two coupling orders: the forward recursion couples the prefix to each successive letter, whereas $\mathcal D$ first couples the two letters. Both give a map from $V_{\rho_w}$ to $V_{\rho_{w-2}}\otimes V_\kappa$, so the contraction reduces to
\begin{equation}
    (\mathbf1_{\rho_{w-2}}\otimes(C^\kappa_{\lambda,\sigma})^\vee)
    (C^{\rho_{w-1}}_{\rho_{w-2},\lambda}\otimes\mathbf1_\sigma)
    C^{\rho_w}_{\rho_{w-1},\sigma}
    \eqqcolon \mathcal W^{\rm F}_{\kappa,\rho_{w-1}}
    C^{\rho_w}_{\rho_{w-2},\kappa}.
    \label{eq:forward-recoupling}
\end{equation}
The recoupling coefficient $\mathcal W^{\rm F}_{\kappa,\rho_{w-1}}$ depends on the external irrep labels, which we suppress. For each intermediate channel $\rho_{w-1}$ we define
\begin{equation}
    \widecheck{\mathcal D}^{\rm F}_{\lambda,\sigma;\kappa}
    :=\mathcal W^{\rm F}_{\kappa,\rho_{w-1}}
    \widehat{\mathcal D}_{\lambda,\sigma;\kappa}.
    \label{eq:Dhat-definition}
\end{equation}

Substituting these definitions into \eqref{eq:F-substituted} and extracting the common CG embedding $C^{\rho_w}_{\rho_{w-2},\kappa}$ gives the forward recursion in multiplicity space,
\begin{equation}
    \sum_{\rho_{w-1},\lambda,\sigma}
    \widehat F^{(w-1)}_{\rho_{w-2},\lambda;\rho_{w-1}}
    \widehat F^{(w)}_{\rho_{w-1},\sigma;\rho_w}
    \widecheck{\mathcal D}^{\rm F}_{\lambda,\sigma;\kappa}
    =0 .
    \label{eq:reduced-F-equation}
\end{equation}
Given $\widehat F^{(w-1)}$, the next forward coproduct tensor $\widehat F^{(w)}$ is obtained from the kernel
\begin{equation}
    \widehat F^{(w)}
    =\mathop{\ker}_{(\rho_{w-1},\sigma)}
    \left[
    \sum_\lambda
    \widehat F^{(w-1)}_{\rho_{w-2},\lambda;\rho_{w-1}}
    \widecheck{\mathcal D}^{\rm F}_{\lambda,\sigma;\kappa}\right].
    \label{eq:reduced-F-kernel}
\end{equation}
For each output irrep $\rho_w$, the matrix has rows labeled by weight-$(w-2)$ forward-space and equation copies, and columns labeled by old-basis and letter copies. The irrep decomposition thus splits the full recursion into smaller, independent systems. Solving only for multiplicity coefficients reduces the linear-algebra workload, while processing the blocks separately lowers peak memory requirements. For fixed $\rho_w$, the numbers of candidate coefficients and equation coordinates are
\begin{equation*}
    N_{\Fsector{\rho_w}}^{(w)}
    =\sum_{\rho_{w-1},\sigma}\nu^{\rho_w}_{\rho_{w-1},\sigma}
    \mF{w-1}{\rho_{w-1}}\dim\Lambda_\sigma,
    \qquad
    n_{{\rm eq},\rho_w}^{(w)}
    =\sum_{\rho_{w-2},\kappa}\nu^{\rho_w}_{\rho_{w-2},\kappa}
    \mF{w-2}{\rho_{w-2}}\dim Q_\kappa,
\end{equation*}
where $\nu^\rho_{\sigma\lambda}$ is one when $\rho$ occurs in $\sigma\otimes\lambda$ and zero otherwise. The candidate counts already exclude forbidden CG channels.

\paragraph{Example: from weight one to weight two in irrep blocks.} We now repeat the example of Sec.~\ref{sec:forward} in the symmetry-adapted basis. For this example, abbreviate $\rho_2,\rho_1,\rho_0$ as $\rho,\sigma,\tau$ and denote the appended letter irrep by $\lambda$. The first-entry seed is $\HF{1}=A_1^+\oplus E^+$. Its 27 weight-two candidates decompose as
\begin{equation}
\begin{aligned}
    \HF{1}\otimes\mathcal L_{\rm hex}
    &=(A_1^{+}\oplus E^{+})\otimes(2A_1^{+}\oplus 2E^{+}\oplus A_1^{-}\oplus E^{-}) \\
    &=4A_1^+\oplus2A_2^+\oplus6E^+
    \oplus2A_1^-\oplus A_2^-\oplus3E^- .
\end{aligned}
    \label{eq:w2-decomposition}
\end{equation}
We solve \eqref{eq:reduced-F-kernel} for each output irrep $\rho$. Since $\HF{0}$ is trivial, $\tau=A_1^+$ and the allowed equation channel is $\kappa=\rho$. Thus $n_{\rm eq,\rho}^{(2)}=\dim Q_\rho$: four for $A_1^+$, three for $A_1^-$ and $A_2^\pm$, and seven for $E^\pm$ (Appendix~\ref{app:local}). We denote the assembled matrix for each output by $(\widehat F^{(1)}\widecheck{\mathcal D}^{\rm F})^\rho$, with the contraction understood as in \eqref{eq:reduced-F-kernel}.

\paragraph{$\rho=A_1^+$.} The allowed input channels are $A_1^+\otimes A_1^+$ and $E^+\otimes E^+$. Each has one first-entry copy and two letter copies, giving $N_{\Fsector{A_1^+}}^{(2)}=4$. To write these candidates explicitly, define, for either $x=(a,b,c)$ or $x=(m_u,m_v,m_w)$,
$p_x=[x_1]+[x_2]+[x_3]$, $e_{x,+}=[x_1]-2[x_2]+[x_3]$ and $e_{x,-}=[x_1]-[x_3]$. We use the subscripts $a,m$ to label these two families, corresponding to the index $\ell=1,2$. The candidates are
\begin{equation}
\begin{array}{ll}
    K_1=p_a\otimes p_a,&K_2=p_a\otimes p_m,\\
    K_3=e_{a,+}\otimes e_{a,+}+3e_{a,-}\otimes e_{a,-},&
    K_4=e_{a,+}\otimes e_{m,+}+3e_{a,-}\otimes e_{m,-}.
\end{array}
    \label{eq:w2-candidates}
\end{equation}
The factor 3 comes from the singlet CG map $C^{A_1}_{EE}$ in Appendix~\ref{app:CG}. Evaluating the four $A_1^+$ equation copies on these candidates and omitting zero rows after row reduction gives
\begin{equation}
    (\widehat F^{(1)}\widecheck{\mathcal D}^{\rm F})^{A_1^+}
    =\begin{pmatrix}6&0&-12&0\\0&3&0&12\\0&0&0&0\\0&0&0&0\end{pmatrix}
    \;\xrightarrow{\ \mathrm{rref}\ }\;
    \begin{pmatrix}1&0&-2&0\\0&1&0&4\end{pmatrix}.
    \label{eq:w2-kernel}
\end{equation}
The multiplicity kernel is spanned by $z=(2,0,1,0)$ and $(0,-4,0,1)$: $2K_1+K_3$ and $K_4-4K_2$ span the two singlets.

\paragraph{$\rho=E^+$.} The channels $A_1^+\otimes E^+$, $E^+\otimes A_1^+$ and $E^+\otimes E^+\to E^+$ each contribute two candidates, giving six multiplicity columns. The seven equation copies give a $7\times6$ system of rank four, whose two-dimensional kernel specifies two copies of $E^+$. The same multiplicity coefficients determine both carrier components through the CG maps, so one kernel calculation gives all four symbols. Appendix~\ref{app:weight-two-blocks} gives the explicit candidates, matrix and resulting words.

\paragraph{Remaining irreps.} The $A_2^+$, $A_1^-$, $A_2^-$ and $E^-$ systems have full column rank and hence no nonzero solutions; their explicit constraints are also given in Appendix~\ref{app:weight-two-blocks}.

The resulting space $\HF{2}=2A_1^+\oplus2E^+$ has dimension six, in agreement with the kernel of the $41\times27$ matrix in Sec.~\ref{sec:forward}. We obtain it from six independent systems, each with only the allowed input channels and the matching equation copies. The kernel vectors give the multiplicity coefficients $\widehat F$ needed at the next weight.

\paragraph{Backward recursion.}
The same construction propagates the last-entry conditions of Sec.~\ref{sec:kinematics} by prepending letters. Let $\mathcal P=\mathbb Q$ for MHV, while for NMHV let $\mathcal P$ be the five-dimensional prefactor space defined by \eqref{eq:R-relation}, with formal basis vectors $e_A$. The seed $\HB{1}\subset\mathcal L\otimes\mathcal P$ specifies the allowed last-letter combinations. We define $\HB{w}\subset\mathcal L^{\otimes w}\otimes\mathcal P$ by this last-entry condition and all internal two-slot relations, and set $\HB{0}=\mathcal P$. Parity$\times$dihedral acts on the letters and prefactors together.

The MHV seed is \eqref{eq:mhv-last}; the NMHV seed has dimension 18 and is given explicitly in Appendix~\ref{app:terminal}. Their irrep decompositions are
\begin{equation}
\begin{split}
    \mathcal H_{\mathrm B,\rm MHV}^{(1)}
    &=A_1^+\oplus E^+\oplus A_1^-\oplus E^-,\\
    \mathcal H_{\mathrm B,\rm NMHV}^{(1)}
    &=2A_1^+\oplus A_2^+\oplus3E^+
    \oplus2A_1^-\oplus A_2^-\oplus3E^-.
\end{split}
    \label{eq:backward-seeds}
\end{equation}
All irrep sectors are retained, since non-singlet backward symbols can pair with non-singlet forward symbols to form an invariant amplitude.

Choose basis symbols $S^{j_w}$, with $j_w=1,\ldots,n_{\mathrm B}^{(w)}=\dim\HB{w}$. Expanding in the first letter defines the backward coefficients:
\begin{equation}
    S^{j_w}_{\alpha_1\cdots\alpha_w;A}
    =L^{(w)}_{j_w,\alpha_1,j_{w-1}}
    S^{j_{w-1}}_{\alpha_2\cdots\alpha_w;A}.
    \label{eq:L-definition}
\end{equation}
The three indices of $L^{(w)}$ label the new basis, the prepended letter and the old basis; the prefactor index $A$ stays at the right end. Decomposing $\HB{w}=\bigoplus_\rho\MB{w}{\rho}\otimes V_\rho$, with $\mB{w}{\rho}=\dim\MB{w}{\rho}$, gives
\begin{equation}
    L^{(w)}
    =\left[
    \widehat L^{(w)}_{\rho_w;\lambda,\rho_{w-1}}
    \otimes \big(C^{\rho_w}_{\lambda,\rho_{w-1}}\big)^{\mathrm T}
    \right]_{\rho_w,(\lambda,\rho_{w-1})}.
    \label{eq:L-decomposition}
\end{equation}
Only the newly formed first pair remains to be constrained. Substituting two successive expansions and the block decompositions of $L$ and $\mathcal D$ into \eqref{eq:local-constraint} gives
\begin{equation}
\begin{aligned}
    0={}&\sum_{\rho_{w-1},\lambda,\sigma}
    \widehat L^{(w)}_{\rho_w;\lambda,\rho_{w-1}}
    \widehat L^{(w-1)}_{\rho_{w-1};\sigma,\rho_{w-2}}
    \widehat{\mathcal D}_{\lambda,\sigma;\kappa}\\
    &\times\underbrace{\big((C^\kappa_{\lambda,\sigma})^\vee\otimes\mathbf1_{\rho_{w-2}}\big)
        \big(\mathbf1_\lambda\otimes C^{\rho_{w-1}}_{\sigma,\rho_{w-2}}\big)
        C^{\rho_w}_{\lambda,\rho_{w-1}}}_{\text{CG contraction}}.
\end{aligned}
    \label{eq:L-substituted}
\end{equation}
Here the recursion couples the second letter to the shorter tail before prepending the first, whereas $\mathcal D$ couples the two letters. Their recoupling is
\begin{equation}
    \big((C^\kappa_{\lambda,\sigma})^\vee\otimes\mathbf1_{\rho_{w-2}}\big)
    \big(\mathbf1_\lambda\otimes C^{\rho_{w-1}}_{\sigma,\rho_{w-2}}\big)
    C^{\rho_w}_{\lambda,\rho_{w-1}}
    \eqqcolon\mathcal W^{\rm B}_{\kappa,\rho_{w-1}}
    C^{\rho_w}_{\kappa,\rho_{w-2}}.
    \label{eq:backward-recoupling}
\end{equation}
As in the forward case, we combine the recoupling coefficient with $\widehat{\mathcal D}$:
\begin{equation}
    \widecheck{\mathcal D}^{\rm B}_{\lambda,\sigma;\kappa}
    :=\mathcal W^{\rm B}_{\kappa,\rho_{w-1}}
    \widehat{\mathcal D}_{\lambda,\sigma;\kappa}.
    \label{eq:Dcheck-backward}
\end{equation}

Substituting these definitions into \eqref{eq:L-substituted} and extracting the common CG embedding $C^{\rho_w}_{\kappa,\rho_{w-2}}$ gives the backward recursion in multiplicity space,
\begin{equation}
    \sum_{\rho_{w-1},\lambda,\sigma}
    \widehat L^{(w)}_{\rho_w;\lambda,\rho_{w-1}}
    \widehat L^{(w-1)}_{\rho_{w-1};\sigma,\rho_{w-2}}
    \widecheck{\mathcal D}^{\rm B}_{\lambda,\sigma;\kappa}=0.
    \label{eq:reduced-L-equation}
\end{equation}
With $\widehat L^{(w-1)}$ known, the kernel determines $\widehat L^{(w)}$ independently for each output irrep, just as in the forward recursion. The coordinate expressions and kernel prescriptions are given in Appendix~\ref{app:backward-coordinates}. The first extension gives 25 MHV and 58 NMHV weight-two symbols, from 54 and 162 candidates respectively. Stronger, amplitude-dependent multiple-last-entry data can also be supplied as seeds \cite{Basso:2024hlx}.

\paragraph{Hexagon symbol spaces through weight nineteen.} The forward spaces retain their full representation content. Table~\ref{tab:forward-dimensions} gives their irrep multiplicities through weight 19. Their weighted sum is the total dimension,
\begin{equation}
    n_{\mathrm F}^{(w)}=\sum_\rho (\dim\rho)\mF{w}{\rho}.
    \label{eq:dimension-sum}
\end{equation}
These counts refer to the symbol spaces defined by the first-entry, integrability and cluster-adjacency conditions above. Backward dimensions and representative reduced-system sizes are given in Appendix~\ref{app:computation}.

\begin{table}[htbp]
    \centering\small
    \begin{tabular}{rrrrrrrr}
        \toprule
        $w$&$A_1^+$&$A_2^+$&$E^+$&$A_1^-$&$A_2^-$&$E^-$&$\dim\HF{w}$\\
        \midrule
        1&1&0&1&0&0&0&3\\
        2&2&0&2&0&0&0&6\\
        3&3&1&4&1&0&0&13\\
        4&6&2&8&0&0&1&26\\
        5&10&5&15&2&0&2&51\\
        6&19&10&28&3&2&4&98\\
        7&32&19&52&6&3&10&184\\
        8&57&37&94&12&8&19&340\\
        9&100&68&166&22&17&37&613\\
        10&169&122&292&39&31&70&1085\\
        11&289&214&501&68&60&127&1887\\
        12&482&371&850&120&107&222&3224\\
        13&800&623&1423&201&187&387&5431\\
        14&1313&1041&2351&338&318&651&9014\\
        15&2138&1709&3839&559&535&1084&14787\\
        16&3445&2771&6213&902&873&1772&23961\\
        17&5517&4449&9959&1455&1415&2859&38472\\
        18&8778&7076&15838&2299&2256&4540&61165\\
        19&13870&11162&25028&3611&3545&7146&96536\\
        \bottomrule
    \end{tabular}
    \caption{Irrep multiplicities of the forward symbol spaces defined in Sec.~\ref{sec:forward}. The six irrep columns give $m_{\Fsector{\rho}}^{(w)}$; each $E^\pm$ copy contributes two dimensions to the total.}
    \label{tab:forward-dimensions}
\end{table}

At weight 19, the forward recursion has $9n_{\mathrm F}^{(18)}=550485$ carrier-level candidates. The largest reduced system has $108695$ candidate columns. Weighting the six kernel dimensions by the corresponding irrep dimensions gives $n_{\mathrm F}^{(19)}=96536$. The reduced recurrence stores $1173056558$ nonzero rational coefficients. Both the elimination and the subsequent recursion work with this reduced representation.

\begin{figure}[!htbp]
    \centering
    \includegraphics[width=0.99\linewidth]{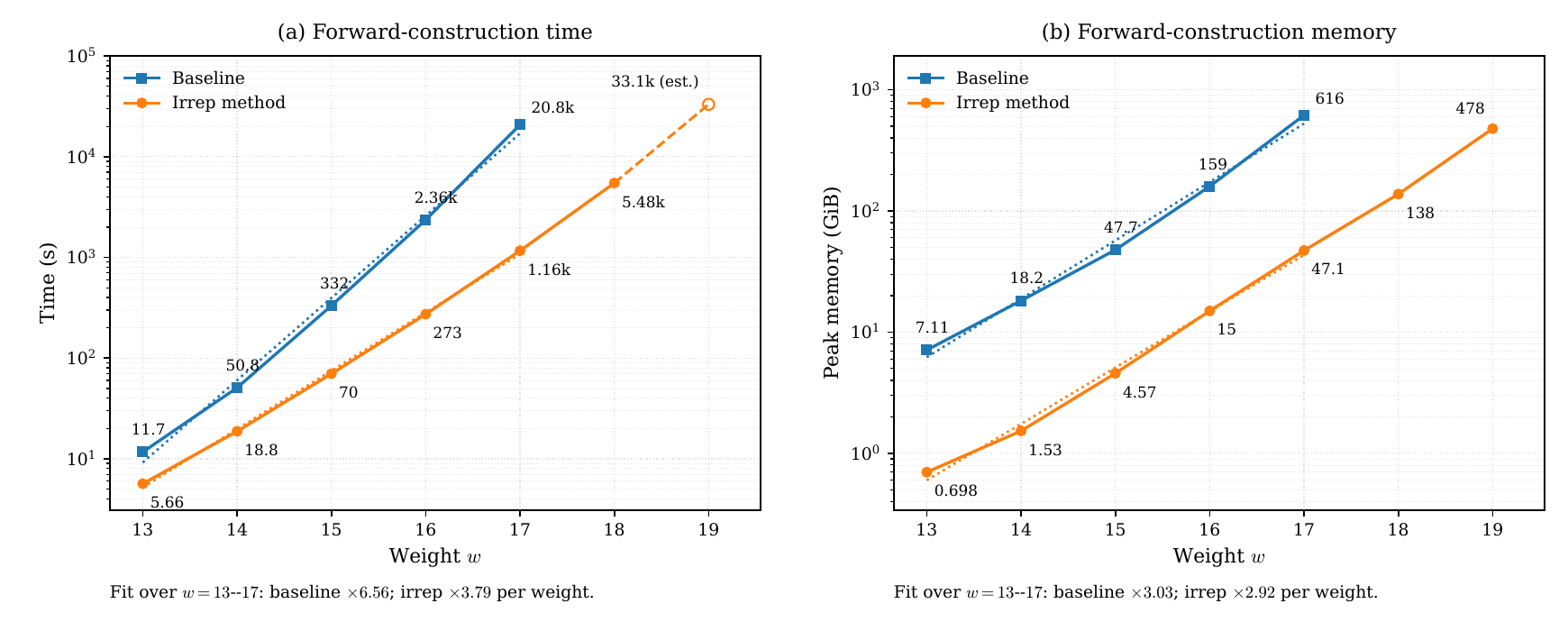}
    \caption{Forward-construction time and memory use. Squares show the non-irrep baseline and circles the irrep method. Dotted lines are log-linear fits over $w=13$--17. The open weight-19 runtime marker and dashed continuation indicate an estimate. Table~\ref{tab:scaling-data} gives the data and Appendix~\ref{app:benchmarks} describes the measurements.}
    \label{fig:benchmark}
\end{figure}

The reduction is also visible in the computational cost. Figure~\ref{fig:benchmark} compares the irrep calculation with the unsymmetrized recurrence. Over the common range $w=13$--17, log-linear fits give effective time multipliers of $6.56$ per weight for the baseline and $3.79$ for the irrep construction. The corresponding memory multipliers are $3.03$ and $2.92$, with substantially lower memory use for the irrep calculation throughout the range. Appendix~\ref{app:benchmarks} gives the data and measurement definitions.

\section{Symmetry-adapted sewing}
\label{sec:sewing}

The forward and backward spaces incorporate the first- and last-entry conditions from opposite ends. Sewing joins a weight-$h$ forward symbol to a weight-$k$ backward symbol, with $h+k=2L$, and imposes integrability and cluster adjacency across their common boundary. We first review the sewing-matrix representation \cite{Basso:2024hlx} and its recursive implementation \cite{He:2025tyv}, then use parity$\times$dihedral symmetry to reduce both its unknown coefficients and its equations.

\FloatBarrier
\subsection{The sewing-matrix representation}
\label{sec:sewing-matrix}

For a split $h|k$ of the total weight, with $h+k=2L$ and $h,k\geq1$, a candidate symbol has the expansion
\begin{equation}
    S=M^{(h,k)}_{i_hj_k}\,S^{i_h}\otimes S^{j_k},
    \label{eq:sewing-representation}
\end{equation}
where $S^{i_h}$ and $S^{j_k}$ are the forward and backward basis symbols, respectively. The tensor product concatenates their words, retaining any prefactor in the backward factor. The \emph{sewing matrix} $M^{(h,k)}$ contains the rational coefficients in these two bases.

The first/last-entry conditions and all $\mathcal D$-conditions within either factor are already satisfied. Only the pair in slots $h,h+1$ remains. Substituting the expansions of $S^{i_h}$ and $S^{j_k}$ exposes this pair, and the condition~\eqref{eq:local-constraint} becomes
\begin{equation}
    F^{(h)}_{i_{h-1},\alpha,i_h}
    M^{(h,k)}_{i_hj_k}
    L^{(k)}_{j_k,\beta,j_{k-1}}
    \mathcal D_{\alpha\beta q}=0.
    \label{eq:seam}
\end{equation}
The lower-weight forward and backward basis symbols are independent, so each $(i_{h-1},q,j_{k-1})$ labels an equation on the unknown entries $(i_h,j_k)$ of $M$. Conversely, any symbol satisfying the first/last-entry and internal conditions on both sides can be expanded in these complete forward and backward bases. The common kernel therefore gives the two-sided symbol space. For an invariant amplitude we take the kernel within the singlet sector, as described in Sec.~\ref{sec:singlet-candidates}. Denote the resulting basis matrices by $M^{I,(h,k)}$ and the corresponding symbols by $S^I$. The symbol of a physical amplitude is then specified by
\begin{equation}
    M^{(h,k)}=c_I M^{I,(h,k)},\qquad S=c_I S^I.
    \label{eq:sewn-basis}
\end{equation}
For fixed $h$ and $k$ we suppress the superscript $(h,k)$.

For example, the one-loop MHV symbol follows from \eqref{eq:normalization}:
\begin{equation}
    \mathcal S[\mathcal E_{6,0}^{(1)}]
    =[u,m_u]+[v,m_v]+[w,m_w]
    =-\frac12\big([b,m_u]+[c,m_u]+\text{cyclic images}\big).
    \label{eq:E1-symbol}
\end{equation}
In the forward basis $([a],[b],[c])$ and backward basis
$([m_u],[m_v],[m_w],[y_u],[y_v],[y_w])$, its $1|1$ sewing matrix is
\begin{equation}
    M^{(1,1)}=-\frac12
    \begin{pmatrix}
        0&1&1&0&0&0\\1&0&1&0&0&0\\1&1&0&0&0&0
    \end{pmatrix}.
    \label{eq:E1-matrix}
\end{equation}
It satisfies \eqref{eq:seam} and gives $(K_4-4K_2)/12$ in the singlet basis of \eqref{eq:w2-candidates}. Below we recover this matrix directly from invariant sewing.

\subsection{Invariant sewing candidates}
\label{sec:singlet-candidates}

The full hexagon amplitude is a parity-even dihedral singlet, denoted $\mathbf1=A_1^+$. For NMHV, the symmetry acts on the coefficient functions $E,\widetilde E$ together with their $R$-invariant prefactors. We therefore construct the sewing ansatz directly in the singlet subspace, avoiding the construction and subsequent elimination of non-singlet candidates.

Since the hexagon irreps are self-dual, only forward and backward symbols in the same irrep $\rho$ can pair to form a singlet. Their carrier spaces have a unique singlet pairing, while their copy spaces remain independent. Hence
\begin{equation}
    \big(\HF{h}\otimes\HB{k}\big)^G
    \simeq\bigoplus_\rho\MF{h}{\rho}\otimes\MB{k}{\rho}.
    \label{eq:invariant-space}
\end{equation}
The superscript $G$ denotes the invariant subspace. In each allowed block, the sewing matrix takes the form
\begin{equation}
    M=\widehat M_\rho\otimes C^{\mathbf1}_{\rho,\rho}.
    \label{eq:M-decomposition}
\end{equation}
The two indices of $\widehat M_\rho$, suppressed here, label a forward copy and a backward copy of $\rho$. Thus each pair of copies contributes one unknown. As with $F$ and $L$, the CG tensor supplies the carrier dependence; the bootstrap determines only the multiplicity coefficients. This substantially reduces the number of unknowns in the sewing equations, as shown in Table~\ref{tab:physical-determination}. For the one-loop MHV example worked out below, the 18 sewing coefficients reduce to two, one in the $A_1^+$ channel and one in the $E^+$ channel. Appendix~\ref{app:sewing-coordinates} gives the coordinate form and the corresponding symbol expansion.

For any finite group $G$ preserving $\HF{h}$ and $\HB{k}$, averaging its action on their tensor product projects onto the singlet subspace. The trace of this projector is the number $n_{\rm inv}(h,k)$ of invariant candidates. Thus, for a singlet observable, the fraction of candidate coefficients eliminated by symmetry for any split $h|k$ is
\begin{equation}
    R(h,k)=1-\frac{1}{|G|}
    \left[
    1+\sum_{g\neq e}
    \frac{\chi_{\mathrm F}^{(h)}(g)\chi_{\mathrm B}^{(k)}(g)}
    {n_{\mathrm F}^{(h)}n_{\mathrm B}^{(k)}}
    \right].
    \label{eq:symmetry-reduction}
\end{equation}
Here $e$ is the identity and $\chi_{\mathrm F}^{(h)}$ and $\chi_{\mathrm B}^{(k)}$ are the characters of the forward and backward spaces, of dimensions $n_{\mathrm F}^{(h)}$ and $n_{\mathrm B}^{(k)}$, respectively. Keeping only the identity term gives the reference value $1-1/|G|$, independent of how the total weight is split. This is an upper bound on $R(h,k)$ whenever the sum over $g\ne e$ is nonnegative. For the hexagon, $G=D_3\times\mathbb Z_2^{\rm parity}$ has order 12, giving $11/12\simeq91.67\%$.

For $(2L-1)|1$ sewing, the MHV seed in \eqref{eq:backward-seeds} contains one $A_1$ and one $E$ in each parity sector. Its character is $2$ on the three $D_3$ reflections unaccompanied by parity and vanishes on all other nonidentity elements. The NMHV seed differs by one copy of the regular representation of $G$, so the two characters agree away from the identity. Set $h=2L-1$ and $n=n_{\mathrm F}^{(h)}$. Summing over both parity sectors gives the trace of any such reflection on $\HF{h}$,
\begin{equation*}
    t=\mF{h}{A_1^+}+\mF{h}{A_1^-}-\mF{h}{A_2^+}-\mF{h}{A_2^-}.
\end{equation*}
We thus obtain the singlet counts $n_{\rm inv}(2L-1,1)$ for the two helicity sectors,
\begin{equation}
    N_{\rm MHV}=\frac{n+t}{2},
    \qquad
    N_{\rm NMHV}=\frac{3n+t}{2}.
\end{equation}
Relative to the full counts $6n$ and $18n$, respectively, the reductions are
\begin{equation}
    R_{\rm MHV}=\frac{11}{12}-\frac{t}{12n},
    \qquad
    R_{\rm NMHV}=\frac{11}{12}-\frac{t}{36n}.
    \label{eq:single-letter-reduction}
\end{equation}
These expressions reproduce the candidate counts and reductions in Table~\ref{tab:physical-determination}. The reflection trace is positive at every weight in Table~\ref{tab:forward-dimensions}, so $R_{\rm MHV}<R_{\rm NMHV}<11/12$ for $1\leq L\leq10$. For $3\leq L\leq10$, the largest value of $t/n$ is $7/51$, attained at three loops. Since $7/51<1/5$, both reductions exceed $90\%$. At ten loops, $n=96536$ and $t=2774$, giving $t/n\simeq2.87\%$ and reductions of $91.43\%$ and $91.59\%$, respectively. Both reductions tend to $11/12$ if and only if $t/n\to0$ as $L\to\infty$, which we have not established.

\subsection{Sewing equations in multiplicity space}
\label{sec:recoupling}

The sewing map~\eqref{eq:seam} is also an intertwiner. Acting on the invariant candidates, it gives equations in
\begin{equation}
    \big(\HF{h-1}\otimes\mathcal Q\otimes\HB{k-1}\big)^G.
    \label{eq:invariant-target}
\end{equation}
Only this invariant part of the equation space needs to be assembled. Label the lower-weight forward and backward symbols by $\rho_{h-1}$ and $\tau_{k-1}$, and the two exposed letters by $\lambda,\sigma$ in word order. Substituting the block decompositions of $F,M,L$ and $\mathcal D$ into \eqref{eq:seam} gives
\begin{equation}
\begin{aligned}
    0={}&\sum_{\rho,\lambda,\sigma}
    \widehat F^{(h)}_{\rho_{h-1},\lambda;\rho}
    \widehat M_\rho
    \widehat L^{(k)}_{\rho;\sigma,\tau_{k-1}}
    \widehat{\mathcal D}_{\lambda,\sigma;\kappa}\\
    &\times\underbrace{
        \big(\mathbf1_{\rho_{h-1}}\otimes(C^\kappa_{\lambda,\sigma})^\vee\otimes\mathbf1_{\tau_{k-1}}\big)
        \big(C^\rho_{\rho_{h-1},\lambda}\otimes C^\rho_{\sigma,\tau_{k-1}}\big)
        C^{\mathbf1}_{\rho,\rho}}_{\text{CG contraction}}.
\end{aligned}
    \label{eq:sew-substituted}
\end{equation}
The candidate first couples each end to its adjacent letter and pairs the resulting irreps into a singlet. The tensor $\mathcal D$ instead couples the middle two letters to $\kappa$. For the hexagon group, $\rho_{h-1}\otimes\kappa\otimes\tau_{k-1}$ contains at most one singlet. Denote its embedding by $I_{\rho_{h-1},\kappa,\tau_{k-1}}$. The CG contraction therefore reduces to
\begin{equation}
    \big(\mathbf1_{\rho_{h-1}}\otimes(C^\kappa_{\lambda,\sigma})^\vee\otimes\mathbf1_{\tau_{k-1}}\big)
    \big(C^\rho_{\rho_{h-1},\lambda}\otimes C^\rho_{\sigma,\tau_{k-1}}\big)
    C^{\mathbf1}_{\rho,\rho}
    \eqqcolon\mathcal W^{\rm S}_{\kappa,\rho}\,
    I_{\rho_{h-1},\kappa,\tau_{k-1}}.
    \label{eq:recoupling-coefficient}
\end{equation}
Here $\mathcal W^{\rm S}_{\kappa,\rho}$ changes the coupling channel from the source pairing $\rho$ to the equation channel $\kappa$. As in the forward and backward recurrences, its external irrep labels are suppressed. The embedding $I$ and the explicit projection that extracts $\mathcal W^{\rm S}$ are given in Appendix~\ref{app:sewing-coordinates}. For each source channel $\rho$ we define
\begin{equation}
    \widecheck{\mathcal D}^{\rm S}_{\lambda,\sigma;\kappa}
    :=\mathcal W^{\rm S}_{\kappa,\rho}\,
    \widehat{\mathcal D}_{\lambda,\sigma;\kappa}.
    \label{eq:Dcheck-sewing}
\end{equation}

Substituting these definitions into \eqref{eq:sew-substituted} and extracting the common invariant embedding $I_{\rho_{h-1},\kappa,\tau_{k-1}}$ gives the sewing equations in multiplicity space,
\begin{equation}
    \sum_{\rho,\lambda,\sigma}
    \widehat F^{(h)}_{\rho_{h-1},\lambda;\rho}
    \widehat M_\rho
    \widehat L^{(k)}_{\rho;\sigma,\tau_{k-1}}
    \widecheck{\mathcal D}^{\rm S}_{\lambda,\sigma;\kappa}=0.
    \label{eq:reduced-seam}
\end{equation}
The unknowns are the entries of $\widehat M_\rho$. The rows label copies in the lower-weight forward space, equation space and lower-weight backward space whose carriers can form a singlet. All carrier contractions have been absorbed into $\widecheck{\mathcal D}^{\rm S}$, which is precomputed from $\widehat{\mathcal D}$ and the CG maps.

In \eqref{eq:reduced-seam}, contributions from different $\rho$ channels can cancel against one another. The sewing coefficients are therefore determined by solving these channels together. Appendix~\ref{app:recoupling-example} illustrates this mixing with four $E^+$ carriers, for which recoupling is a non-diagonal $3\times3$ rational change of basis.

The numbers of invariant candidates and equation coordinates are
\begin{equation*}
\begin{split}
    n_{\rm inv}(h,k)
    &=\sum_\rho\mF{h}{\rho}\mB{k}{\rho},\\
    n_{\rm eq}^G(h,k)
    &=\sum_{\rho_{h-1},\kappa,\tau_{k-1}}
    \mF{h-1}{\rho_{h-1}}(\dim Q_\kappa)\mB{k-1}{\tau_{k-1}}\dim\operatorname{Inv}_G
    (V_{\rho_{h-1}}\otimes V_\kappa\otimes V_{\tau_{k-1}}).
\end{split}
\end{equation*}
These are the source and target sizes before elimination. Table~\ref{tab:sewing-dimensions} shows the reductions for MHV sewing at three loop orders; the final column gives the kernel dimension.

\begin{table}[t]
    \centering\small
    \begin{tabular}{rrrrr}
        \toprule
        $L$ & Product candidates & Invariant candidates & Invariant equations & Sewn dimension\\
        \midrule
        8 & $88722$ & $7620$ & $31357$ & $1339$\\
        9 & $230832$ & $19790$ & $83313$ & $3354$\\
        10 & $579216$ & $49655$ & $212651$ & $8226$\\
        \bottomrule
    \end{tabular}
    \caption{MHV sewing at $h|k=(2L-1)|1$. The product space has $6n_{\mathrm F}^{(2L-1)}$ coordinates. Before invariant projection, the equation targets have $369574$, $982401$ and $2507765$ carrier coordinates, respectively. Invariant equation counts include dependent and identically zero rows. The sewn dimension is the kernel dimension after imposing the seam relations.}
    \label{tab:sewing-dimensions}
\end{table}

\paragraph{Example: the one-loop symbol from invariant sewing.}
For the $1|1$ split, $\HF{1}=A_1^+\oplus E^+$ and the MHV backward space is $\HB{1}=A_1^+\oplus E^+\oplus A_1^-\oplus E^-$, each with unit multiplicity. Only the two shared irreps can pair into a singlet:
\begin{equation}
    \big(\HF{1}\otimes\HB{1}\big)^G
    \simeq \big(\MF{1}{A_1^+}\otimes\MB{1}{A_1^+}\big)
    \oplus\big(\MF{1}{E^+}\otimes\MB{1}{E^+}\big).
    \label{eq:sew-one-loop-space}
\end{equation}
This reduces the 18 sewing-matrix entries to two unknowns. Using the singlet CG tensors $g^{A_1^+}=1$ and $g^{E^+}=\operatorname{diag}(1,3)$, the candidate symbol is
\begin{equation}
\begin{split}
    S={}&\widehat M_{A_1^+}\,p_a\otimes p_m
    +\widehat M_{E^+}\big(e_{a,+}\otimes e_{m,+}+3e_{a,-}\otimes e_{m,-}\big)\\
    ={}&\widehat M_{A_1^+}K_2+\widehat M_{E^+}K_4.
\end{split}
    \label{eq:sew-one-loop-candidates}
\end{equation}
The reduced coefficients multiply the candidates $K_2,K_4$ of \eqref{eq:w2-candidates}. The other forward singlet, $2K_1+K_3$, requires $a,b,c$ in the last entry and is excluded by the MHV seed.

The lower-weight forward and backward spaces are both trivial, $\rho_0=\tau_0=\mathbf1$, so the target consists of the four $A_1^+$ equation copies in $\mathcal Q$. Thus $n_{\rm inv}(1,1)=2$ and $n_{\rm eq}^G(1,1)=4$. Here $\kappa=\mathbf1$ and $\lambda=\sigma=\rho$, and the CG contraction in \eqref{eq:recoupling-coefficient} reduces to $(C^{\mathbf1}_{\rho,\rho})^\vee C^{\mathbf1}_{\rho,\rho}=1$. Evaluating the four equation copies on $(K_2,K_4)$ gives rows proportional to $(1,4)$, leaving a single equation,
\begin{equation}
    \widehat M_{A_1^+}+4\widehat M_{E^+}=0.
    \label{eq:sew-one-loop-equation}
\end{equation}
Its kernel is spanned by $(-4,1)$. With the physical normalization $\widehat M=(-4,1)/12$, it reproduces the symbol~\eqref{eq:E1-symbol} and, on restoring the carriers, the $3\times6$ matrix~\eqref{eq:E1-matrix}. At higher weights, sewing can involve the nontrivial recoupling illustrated in Appendix~\ref{app:recoupling-example}.

\paragraph{Removing dependent equations before sewing.}
We can remove dependent equations before completing the sewing contraction. We first contract $\mathcal D$ with either the forward or the backward tensor and row-reduce the resulting matrix. We then contract the independent rows with the other tensor. We choose the order that gives the smaller intermediate matrix. The six-loop NMHV comparison in Appendix~\ref{app:benchmarks} isolates the effect of this row reduction by using irrep coordinates in both calculations.

\subsection{Choice of sewing weights}
\label{sec:sewing-cuts}

The split $h|k$ affects the representation of the symbol space and the cost of constructing it. For fixed first- and last-entry conditions and a fixed constraint tensor $\mathcal D$, the space itself is independent of the split. The recursions impose the constraints on all pairs of adjacent entries within each factor. Sewing imposes them on the remaining pair in slots $h,h+1$. The choice of $h$ and $k$ thus determines how the work is divided between the two recursions and the final coupled system.

For the split $h|k$, singlet projection reduces the number of candidates from $n_{\mathrm F}^{(h)}n_{\mathrm B}^{(k)}$ to $n_{\rm inv}(h,k)$. In the hexagon examples, the forward spaces grow more slowly than the backward spaces, so increasing $h$ at fixed loop order reduces the full product dimension. Table~\ref{tab:ansatz-dim} gives the carrier-level counts for ten-loop MHV sewing, including the further reduction available from bonus double-last-entry relations~\cite{Dixon:2023kop}.
\begin{table}[t]
    \centering\small
    \begin{tabular}{ccccc}
        \toprule
        Split $h|k$ & $16|4$ & $17|3$ & $18|2$ & $19|1$\\
        \midrule
        Candidates & $5966289\;(4408824)$ & $3193176\;(2308320)$ & $1529125\;(1284465)$ & $579216$ \\
        \bottomrule
    \end{tabular}
    \caption{Ten-loop MHV product-space dimensions $n_{\mathrm F}^{(h)}n_{\mathrm B}^{(k)}$ for different splits of the total weight, before singlet selection. Parentheses give the counts with bonus double-last-entry relations imposed on the backward space. These relations do not apply to the weight-one backward space at $19|1$.}
    \label{tab:ansatz-dim}
\end{table}

Without bonus double-last-entry relations, $17|3$ sewing for the ten-loop MHV hexagon gives $275246$ singlets out of $3193176$ candidates (Tables~\ref{tab:ansatz-dim} and~\ref{tab:ff-physical-counting}), a reduction of $91.38\%$ compared with $91.43\%$ for $19|1$.

A smaller sewing ansatz requires a higher-weight forward space. Its recurrence tensors have rapidly growing numbers of nonzero entries, increasing the memory needed both to construct them and to apply subsequent physical conditions. The smallest candidate count therefore need not give the cheapest calculation. In our ten-loop MHV calculation, $17|3$ uses less memory and makes the projections in the remaining physical constraints (collinear, MRK and OPE) easier to handle than $18|2$ or $19|1$. Partial row reduction, as above, provides another way to reduce the sewing cost without extending the forward chain further.

\section{Physical constraints for hexagon amplitudes}
\label{sec:physics}

The sewn spaces already satisfy the first- and last-entry conditions, integrability, cluster adjacency and symmetry. Collinear factorization and matching to multi-Regge and near-collinear OPE data determine a unique symbol in each helicity sector through eleven loops. Table~\ref{tab:physical-determination} gives the number of free parameters after each step through eleven loops. We use $19|3$ sewing for both eleven-loop amplitudes.

\subsection{Imposing the physical constraints}
\label{sec:physical-projections}

Each physical condition relates a limit or an expansion coefficient of $c_I S^I$ to a known target from lower-loop amplitudes or an independent calculation. This gives a linear equation for the coefficients $c_I$ in the sewn basis. We can evaluate successive projections at different splits of the weight using the recursive tensors, without expanding the symbol into words. At each stage the general solution is a particular solution plus a linear combination of the remaining homogeneous directions. We subtract the contribution of the particular solution from the next target and solve for the remaining coefficients.

\paragraph{Collinear factorization.}
In the channel $w\to0$, $u+v\to1$, the BDS remainder satisfies $R_6\to0$. The BDS-like normalized amplitude therefore has a known, nonzero boundary:
\begin{equation}
\begin{gathered}
    \operatorname{LP}_{\rm coll}\mathcal E_{6,0}
    =\exp\!\left[\frac{\Gamma_{\rm cusp}}4
    \operatorname{LP}_{\rm coll}\mathcal E_{6,0}^{(1)}\right],\\
    \operatorname{LP}_{\rm coll}\mathcal E_{6,0}^{(1)}
    =-\frac12\log^2w-\frac12\log^2\frac uv-2\zeta_2.
\end{gathered}
    \label{eq:collinear}
\end{equation}
Here $\operatorname{LP}_{\rm coll}$ retains all leading-power terms, including powers of $\log w$. For the $L$-loop symbol, the target is the $L$th power of the logarithmic part of the one-loop boundary, divided by $L!$, with products evaluated by shuffles. For NMHV, the collinear condition in the same channel reads~\cite{Dixon:2015iva,Caron-Huot:2019vjl,SevenLoopNMHV}
\begin{equation*}
    \operatorname{LP}_{\rm coll}\frac{E(u,v,w)+E(w,u,v)}{2}
    =\operatorname{LP}_{\rm coll}\mathcal E_{6,0}.
\end{equation*}
The corresponding odd combination vanishes in this limit. Symmetry relates the other collinear channels.

\paragraph{Multi-Regge kinematics.}
We first analytically continue $u\to e^{-2\pi i}u$ to reach the nontrivial $2\to4$ region, then take $u\to1$ and $v,w\to0$ at fixed $z,\bar z$, where~\cite{Basso:2014pla,Caron-Huot:2019vjl,SevenLoopNMHV}
\begin{equation*}
    \frac{v}{1-u}=\frac{1}{(1-z)(1-\bar z)},\qquad
    \frac{w}{1-u}=\frac{z\bar z}{(1-z)(1-\bar z)},\qquad
    y_v\to\frac{1-\bar z}{1-z}.
\end{equation*}
The continuation must precede the limit to retain the relevant discontinuity. The Balitsky--Fadin--Kuraev--Lipatov (BFKL) eigenvalue and impact factors determine the high-energy logarithms and their dependence on the two fixed ratios~\cite{Basso:2014pla,Dixon:2012yy}. We convert the Regge input to the BDS-like normalization, including the Regge pole and phase, before matching coefficients to obtain further linear constraints. For NMHV, following Ref.~\cite{SevenLoopNMHV}, we take the holomorphic limit $\bar z\to0$ and match the $u$-channel discontinuity of
\begin{equation*}
    E(u,v,w)+E(w,u,v)+\widetilde E(u,v,w)-\widetilde E(w,u,v).
\end{equation*}

\paragraph{Near-collinear OPE.}
The flux-tube OPE gives power corrections near the collinear boundary~\cite{Alday:2010ku,Basso:2013vsa,Basso:2013aha,Basso:2014koa}. We expand in $T=e^{-\tau}$ at fixed $S=e^\sigma$ and $F_\phi=e^{i\phi}$, using the parametrization in Appendix~\ref{app:ope-matching}. We then compare the powers of $T$, the helicity factors and the logarithms with the OPE predictions. The OPE computes a framed Wilson loop. Converting it to the BDS-like amplitude adds known lower-loop terms at this order, so the matching is linear in the unknown $L$-loop symbol.

These power corrections distinguish symbols with the same collinear and leading-power Regge limits. For MHV, we use the $T^2F_\phi^{\pm2}$ channels, which contain both a charge-two gluon bound state and two same-helicity gluons~\cite{Basso:2014nra}. At eleven loops we also include the single-gluon channels $TF_\phi^{\pm1}$. For NMHV, we match the $TF_\phi^{\pm1}$ and $T^2F_\phi^{\pm2}$ terms of the charged $(1111)$ component, including the charged pentagon factors and the expansion of the rational $R$-invariant prefactors~\cite{Basso:2015rta}.

\subsection{Parameter counts from nine to eleven loops}
\label{sec:hexagon-results}
\label{sec:nine-loop}

At nine loops, the MHV sewn space has dimension $3354$. Collinear factorization leaves 407 parameters, and MRK leaves 40. The $T^2F_\phi^{\pm2}$ OPE data through $S^2$ fix 37 of these; extending the expansion through $S^4$ fixes the remaining three. The 374 OPE equations at this final truncation have rank 40, so their compatibility with the physical targets also provides an overdetermined check. At ten loops, the corresponding sequence is $8226\to1237\to106$, followed by $106\to43\to0$ under the same two OPE truncations. This fixes the MHV symbol at both loop orders.

At eleven loops, collinear factorization reduces the $19939$-dimensional MHV sewn space to $3357$ free parameters, and MRK leaves $631$. Combining the $TF_\phi^{\pm1}$ and $T^2F_\phi^{\pm2}$ channels, we find that the small-$S$ expansion through $S^2$ leaves $547$ parameters and through $S^4$ leaves $254$. Including the $TF_\phi^{\pm1}S^5$ and $T^2F_\phi^{\pm2}S^6$ terms fixes the remaining parameters. The three successive truncations give $546$, $1092$ and $1638$ scalar equations of cumulative ranks $84$, $377$ and $631$, respectively.

\begin{table}[!htbp]
    \centering\small
    \begin{tabular}{lrllrr}
        \toprule
        Sector & $L$ & OPE channels & Expansion range & Before OPE & Remaining\\
        \midrule
        MHV & 9 & $T^2F_\phi^{\pm2}$ & Through $S^2$ & 40 & 3\\
        & 9 & $T^2F_\phi^{\pm2}$ & Through $S^4$ & 40 & 0\\
        & 10 & $T^2F_\phi^{\pm2}$ & Through $S^2$ & 106 & 43\\
        & 10 & $T^2F_\phi^{\pm2}$ & Through $S^4$ & 106 & 0\\
        & 11 & $TF_\phi^{\pm1},\,T^2F_\phi^{\pm2}$ & Through $S^2$ & 631 & 547\\
        & 11 & $TF_\phi^{\pm1},\,T^2F_\phi^{\pm2}$ & Through $S^4$ & 631 & 254\\
        & 11 & $TF_\phi^{\pm1},\,T^2F_\phi^{\pm2}$ & Through $S^6$ & 631 & 0\\
        \midrule
        NMHV & 9 & Charged $(1111)$ & Through $S^{-2}$ & 1 & 0\\
        & 10 & Charged $(1111)$ & Through $S^{-2}$ & 10 & 0\\
        & 11 & Charged $(1111)$ & Through $S^{-2}$ & 46 & 0\\
        \bottomrule
    \end{tabular}
    \caption{OPE constraints from nine to eleven loops. Each row starts from the post-MRK ansatz and includes the input through the stated order. The NMHV expansion is about $S=\infty$.}
    \label{tab:OPE-truncations}
\end{table}

For the nine- and ten-loop NMHV symbols, MRK leaves one and ten free parameters, respectively. The charged OPE input through order $1/S^2$ fixes the remaining parameters in both cases (Table~\ref{tab:OPE-truncations}). At eight loops, the NMHV symbol is already fixed at the MRK step, without OPE input.

At eleven loops, collinear factorization and MRK reduce the $6124$ NMHV parameters to $1719$ and then to $46$. We reexpress these remaining directions and the particular solution at $17|5$ for OPE matching. The $TF_\phi^{\pm1}$ and $T^2F_\phi^{\pm2}$ terms of the charged $(1111)$ component through $1/S^2$ at large $S$ give $1104$ equations of rank $46$, fixing the symbol.

The recursive tensors and the fixed sewing coefficients specify each symbol without a word expansion. The Zenodo data set~\cite{he_2026_23065128} contains both helicity sectors through ten loops. The eleven-loop symbols are available upon request.

\section{The three-particle form factor and antipodal duality}
\label{sec:form-factors}

We apply the same construction to the three-particle form factor of the stress-tensor multiplet. Its alphabet has six letters. We construct our ansatz by applying the antipodal map of Ref.~\cite{Dixon:2021tdw} to the space of sewn MHV hexagon symbols. Within this ansatz, form-factor constraints alone fix the symbols uniquely through eleven loops.

\subsection{Alphabet and backward spaces}
\label{sec:ff-image}

Let $q=p_1+p_2+p_3$ be the operator momentum and define
$\xi_1=s_{12}/q^2$, $\xi_2=s_{23}/q^2$ and $\xi_3=s_{31}/q^2$,
with $\xi_1+\xi_2+\xi_3=1$. In the BDS-like normalization of
Ref.~\cite{Dixon:2022rse}, the finite form factor is
\begin{equation}
\begin{gathered}
    \mathcal E_3=1+\sum_{L\geq1}g^{2L}\mathcal E_3^{(L)}
    =\exp\!\left[\frac{\Gamma_{\rm cusp}}4\mathcal E_3^{(1)}+R_3\right],\\
    \mathcal E_3^{(1)}=2\sum_{i=1}^3
    \operatorname{Li}_2\!\left(1-\frac1{\xi_i}\right),
\end{gathered}
    \label{eq:ff-normalization}
\end{equation}
where $R_3$ is the remainder, starting at two loops. We use the alphabet
\begin{equation}
\begin{gathered}
    \mathcal L_{\rm ff}
    =\{a_{\rm ff},b_{\rm ff},c_{\rm ff},
    d_{\rm ff},e_{\rm ff},f_{\rm ff}\},\\
    a_{\rm ff}=\frac{\xi_1}{\xi_2\xi_3},\qquad
    d_{\rm ff}=\frac{1-\xi_1}{\xi_1},\qquad
    \text{and cyclic images}.
\end{gathered}
    \label{eq:ff-alphabet}
\end{equation}
The symmetry group is $D_3$, acting by permutations of the $\xi_i$.
The first-entry span is generated by
$[a_{\rm ff}],[b_{\rm ff}],[c_{\rm ff}]$, equivalently by
$[\xi_1],[\xi_2],[\xi_3]$. We impose further branch-cut conditions on prefixes of the sewn symbols in Sec.~\ref{sec:ff-determination}.

We construct the backward spaces by reversing hexagon forward symbols and restricting them to $\Delta=0$ under the antipodal map~\cite{Dixon:2021tdw}. In terms of symbol letters, this gives
\begin{equation}
    \mathcal H_{\mathrm B,\mathrm{ff}}^{(w)}
    =\left.
    Ant\!\left(\mathcal H_{\mathrm F,\mathrm{hex}}^{(w)}\right)
    \right|_{\substack{
            (a,b,c)=(d_{\rm ff}^{\,2},e_{\rm ff}^{\,2},f_{\rm ff}^{\,2})\\
            (m_u,m_v,m_w)=(a_{\rm ff},b_{\rm ff},c_{\rm ff})\\
            y_u=y_v=y_w=1}}\,.
    \label{eq:ff-image-space}
\end{equation}
Here  $Ant$ reverses a weight-$w$ word with sign
$(-1)^w$, and the substitutions act in every symbol slot.
In logarithmic notation, $a=d_{\rm ff}^2$ gives
$[a]=2[d_{\rm ff}]$, while $y_u=1$ gives $[y_u]=0$,
with cyclic images. The last-entry span is consequently
$[d_{\rm ff}],[e_{\rm ff}],[f_{\rm ff}]$.

The map commutes with $D_3$, so we can compute its image in each multiplicity space separately. Table~\ref{tab:ff-image-counts} in Appendix~\ref{app:computation} gives the resulting multiplicities.

The restriction to the parity-preserving surface annihilates every word containing a $y$ letter and hence every parity-odd symbol. Comparison of Tables~\ref{tab:forward-dimensions} and~\ref{tab:ff-image-counts} shows that the map is injective on the parity-even subspace through weight eleven. At weight twelve its kernel in this subspace consists of a single $A_1^+$ singlet. At weight nineteen the parity-even forward space has dimension $75088$ and its image has dimension $74880$, leaving a kernel of dimension $208$.

\subsection{Sewing and physical constraints}
\label{sec:ff-determination}

We first sew the MHV hexagon spaces on the full nine-letter alphabet as in Sec.~\ref{sec:sewing}. The resulting symbols satisfy the first- and last-entry conditions, integrability, cluster adjacency and parity$\times$dihedral symmetry. We do not impose the hexagon collinear, multi-Regge or OPE constraints.

We then apply the reversal and letter substitutions in~\eqref{eq:ff-image-space} to the entire sewn space. Only words built from the six parity-even letters survive. At eleven loops, antipodal reversal maps the $19|3$ split of the hexagon symbol to the $3|19$ split of the form-factor symbol. The image inherits relations among three or more consecutive slots from $A_3$. At eight, nine and ten loops, the map reduces the dimensions from $1339$, $3354$ and $8226$ to $1332$, $3331$ and $8161$, respectively.

We impose the form-factor branch-cut conditions~\cite{Dixon:2022rse} on each prefix of the resulting symbols. For each fixed suffix, let $P^{d_{\rm ff}}$ denote the coefficient of $[d_{\rm ff}]$ in the last slot of the prefix. Its leading-power symbol must vanish as $\xi_1\to1$ and $\xi_2,\xi_3\to0$, with cyclic conditions for $[e_{\rm ff}]$ and $[f_{\rm ff}]$. At eight, nine and ten loops, these conditions leave $32$, $49$ and $75$ parameters, respectively (Table~\ref{tab:ff-physical-counting}).

We next require that the $L$th discontinuity of the remainder vanish.
At symbol level, for $L\geq2$, this reads
\begin{equation}
    (\operatorname{Disc}_{\xi_3})^L\mathcal S[R_3^{(L)}]
    =(\operatorname{Disc}_{\xi_3})^L
    \mathcal S\!\left[[\log\mathcal E_3]_{g^{2L}}\right]=0.
    \label{eq:ff-discontinuity}
\end{equation}
The coefficient of $g^{2L}$ in $\log\mathcal E_3$ is $\mathcal E_3^{(L)}$ plus known products of lower-loop terms. Evaluating these products by shuffles gives an inhomogeneous linear constraint on the unknown symbol. We next impose collinear factorization. Since $R_3\to0$, at symbol level the leading-power boundary of $\mathcal E_3$ follows by exponentiating the one-loop boundary in~\eqref{eq:ff-normalization}.

\begin{table}[!htbp]
    \centering\small
    \setlength{\tabcolsep}{3pt}
    \begin{tabular*}{\linewidth}{@{\extracolsep{\fill}}rrrrrrrr@{}}
        \toprule
        $L$ & Hexagon singlets & Image & Branch-cut & $L$-th Disc. & Collinear & OPE LL & OPE NLL\\
        \midrule
        1  & 2          & 1          & 1  & --- & 0  & --- & ---\\
        2  & 25         & 3          & 2  & 0   & 0  & --- & ---\\
        3  & 102        & 9          & 3  & 1   & 1  & 0   & 0\\
        4  & 384        & 25         & 5  & 1   & 1  & 0   & 0\\
        5  & $1355$   & 71         & 8  & 3   & 3  & 0   & 0\\
        6  & $4460$   & 196        & 13 & 3   & 3  & 0   & 0\\
        7  & $13612$  & 520        & 20 & 6   & 6  & 0   & 0\\
        8  & $38989$  & $1332$   & 32 & 6   & 6  & 0   & 0\\
        9  & $105898$ & $3331$   & 49 & 11  & 11 & 0   & 0\\
        10 & $275246$ & $8161$   & 75 & 11  & 11 & 0   & 0\\
        \bottomrule
    \end{tabular*}
    \caption{Form-factor determination through ten loops. The first column after $L$ counts parity-even $D_3$ singlets before hexagon sewing,
        using $1|1$ at one loop and $(2L-3)|3$ otherwise. Antipodal reversal maps $h|k$ to $k|h$.
        The column labeled Image gives the dimension of the antipodal image of the sewn hexagon space.
        Subsequent columns give the remaining dimensions after each form-factor constraint.
        From the discontinuity step onward they count affine parameters. At one loop the discontinuity condition
        is omitted and the normalization is fixed at the collinear step.
        A zero means that no free parameters remain. Dashes in the OPE columns indicate that no further input is needed.}
    \label{tab:ff-physical-counting}
\end{table}

The final input is the form-factor OPE~\cite{Sever:2020jjx,Sever:2021nsq,Sever:2021xga}. We expand in $T=e^{-\tau}$ at fixed $S=e^\sigma$
using the coordinates of Appendix~\ref{app:ope-matching}. As $T\to0$, we approach the collinear boundary $\xi_2=0$.
At the first nontrivial power $T^2$, LL and NLL denote the leading and
next-to-leading logarithmic terms in the remainder expansion,
proportional to $\log^{L-1}T$ and $\log^{L-2}T$, respectively.
Before matching coefficients, we convert the OPE input to $\mathcal E_3$
using \eqref{eq:ff-normalization}. The conversion includes the known
lower-loop terms and generates additional logarithms in the
BDS-like normalization.

Table~\ref{tab:ff-physical-counting} shows how the form-factor constraints fix the symbols. At one loop collinear factorization fixes the normalization. At two loops the vanishing double discontinuity of the remainder fixes the two parameters left by the branch-cut conditions. For $3\leq L\leq10$ the leading logarithm at order $T^2$ suffices to fix the remaining parameters. We retain terms through $S^2$ for $3\leq L\leq6$ and through $S^4$ for $7\leq L\leq10$, including those whose coefficients are predicted to vanish.

At nine and ten loops the discontinuity condition leaves eleven parameters in each case. Collinear factorization imposes no further independent conditions, and the OPE fixes all eleven. Within the antipodal-image ansatz, the form-factor constraints also determine the eleven-loop symbol uniquely.

\subsection{Checking antipodal duality}
\label{sec:ff-antipodal-check}

We apply the antipode and letter substitutions in~\eqref{eq:ff-image-space} to the physical MHV hexagon symbol and express its image in the same recursive bases as the form-factor symbol. At every loop order from one through eleven, the rational coefficients agree entry by entry, including all zeros. This comparison uses the complete symbols and requires no kinematic sampling.

No coefficient of the physical MHV symbol enters the determination of the form-factor coefficients. The antipodal map specifies the candidate space, and the form-factor constraints select a unique element of that space. The agreement therefore tests both antipodal duality within this ansatz and the form-factor OPE input.

\section{Conclusions and outlook}
\label{sec:conclusions}

We have used discrete symmetry to reduce the linear systems that arise in constructing and sewing symbol spaces. The forward and backward recursions separate into independent systems, one for each output irrep. In sewing, different irrep pairs contribute to the same singlet equations and must be treated together.

The characters of the two spaces give the number of invariant sewing coefficients for any split of the weight. For $(2L-1)|1$ hexagon sewing, the NMHV last-entry seed differs from the MHV seed by one copy of the regular representation. The two characters therefore agree away from the identity. Since the NMHV seed has three times the dimension of the MHV seed, the correction to the reference reduction of $11/12$ is exactly one third as large for NMHV as for MHV~\eqref{eq:single-letter-reduction}.

We have determined the six-particle MHV and NMHV symbols and the three-particle form-factor symbol through eleven loops. At eleven loops both helicity sectors use the $96536$-dimensional weight-nineteen forward space in $19|3$ sewing. Its antipodal image gives the $74880$-dimensional backward space in the $3|19$ representation of the form factor (Tables~\ref{tab:forward-dimensions} and~\ref{tab:ff-image-counts}). Form-factor constraints alone fix the coefficients within the antipodal image of the full sewn space. At each loop order the resulting symbol agrees coefficient by coefficient with the antipodal image of the physical MHV hexagon symbol on $\Delta=0$. This agreement tests both antipodal duality and the form-factor OPE input.

Recovering the full amplitudes and form factor requires fixing the terms invisible to the symbol, including products of periods with lower-weight functions. We plan to determine these terms and study the resulting functions in forthcoming joint work~\cite{JointWork}.

We are applying the same method to seven-particle amplitudes with the heptagon alphabet~\cite{Dixon:2016nkn,He:2025tyv} and to four-particle form factors with rational and algebraic letters~\cite{Dixon:2024yvq,He:2026ddp,He:2026kdq}. To use the singlet count in~\eqref{eq:symmetry-reduction}, the group must preserve the forward and backward spaces separately, including any prefactors, and the full observable must be invariant.

Keeping only the identity in the group average gives a reference reduction of $1-1/|G|$. The actual reduction depends on the characters of both spaces. For the MHV heptagon, $G=D_7\times\mathbb Z_2^{\rm parity}$ gives $27/28\simeq96.43\%$. At seven points parity exchanges the NMHV and $\mathrm{N}^2\mathrm{MHV}$ sectors. To include parity in this case, one must treat the two sectors together with their prefactors.

For the four-particle form factor, the reference value is $7/8=87.5\%$ for $D_4$ alone. It increases to $15/16=93.75\%$ if both spaces admit an independent parity symmetry commuting with $D_4$. Additional Galois symmetries of the algebraic letters may reduce the count further. Since parity itself is one of the square-root sign flips, it must be counted only once.

The hexagon forward and backward spaces constructed here have sufficient weight for a $19|5$ split at twelve loops. Whether the calculation is practical depends on the cost of sewing and of imposing the physical constraints. Improvements in these steps could also make higher loop orders accessible.

We are studying the structure of the symbol spaces and of the physical symbols they contain. Cao et al.~\cite{GoodBasis} are pursuing a related approach through the construction of good bases. One long-term goal is to determine the physical symbols from their mathematical structure alone, without imposing new boundary data at each loop order.

For the hexagon spaces, a specific question arises from~\eqref{eq:single-letter-reduction}. Does the trace of a reflection on the forward space of weight $2L-1$ grow more slowly than the dimension of that space? Equivalently, do the MHV and NMHV reductions for $(2L-1)|1$ sewing both tend to $11/12$ as $L\to\infty$?

\section*{Acknowledgments}
We thank Lance J.~Dixon for sharing an early draft of his work with Falko Dulat on the seven-loop NMHV amplitude. We also thank the authors of Ref.~\cite{GoodBasis} for coordinating with us.
This work was supported by the National Natural Science Foundation of China (Grant Nos.~12225510 and 12247103) and by the New Cornerstone Science Foundation.
We used GPT-6 Astra to assist with code development and manuscript preparation.

\FloatBarrier
\appendix
\addtocontents{toc}{\protect\setcounter{tocdepth}{2}}

\section{Conventions and inputs}
\label{app:conventions}

\subsection{Amplitude normalization}
\label{app:normalization}

The Bern--Dixon--Smirnov (BDS) ansatz factors off the universal infrared singularities \cite{Bern:2005iz}. Here instead we use the BDS-like normalization, in which the extended Steinmann and cluster-adjacency conditions take their simplest form \cite{Caron-Huot:2016owq,Caron-Huot:2019bsq}:
\begin{equation}
    \mathcal A_6^{\rm MHV}=\mathcal A_6^{\rm BDS\text{-}like}\,\mathcal E_{6,0},
    \qquad
    \mathcal A_6^{\rm NMHV}=\mathcal A_6^{\rm BDS\text{-}like}\,\mathcal E_{6,1}.
    \label{eq:finite-amplitudes}
\end{equation}
Here the MHV tree prefactor is included in $\mathcal A_6^{\rm BDS\text{-}like}$. The finite MHV quantity $\mathcal E_{6,0}$ is a scalar function, whereas $\mathcal E_{6,1}$ retains the NMHV Grassmann dependence. Each has a loop expansion $\mathcal E_{6,j}=\sum_{L\geq0}g^{2L}\mathcal E_{6,j}^{(L)}$, for $j=0,1$.

The BDS remainder $R_6$ and the BDS-like amplitude $\mathcal E_{6,0}$ are related by
\begin{equation}
    \mathcal E_{6,0}
    =\exp\!\left[R_6+\frac{\Gamma_{\rm cusp}}4\mathcal E_{6,0}^{(1)}\right],
    \qquad
    \mathcal E_{6,0}^{(1)}=\sum_{x\in\{u,v,w\}}\operatorname{Li}_2(1-x^{-1}),
    \label{eq:normalization}
\end{equation}
where $\Gamma_{\rm cusp}=4g^2+O(g^4)$ and $R_6$ starts at two loops. The additional cosmic normalization used in function-level studies is a coupling-dependent constant. Its positive-weight terms do not change the symbols considered here \cite{Caron-Huot:2019bsq,Caron-Huot:2019vjl}.

The functions $E$ and $\widetilde E$ in \eqref{eq:nmhv-decomposition} are the corresponding NMHV ratio functions multiplied by $\mathcal E_{6,0}$. At tree level, $E=1$ and $\widetilde E=0$. By~\eqref{eq:R-relation}, adding the same cyclically symmetric function to all three cyclic images of $\widetilde E$ leaves the amplitude unchanged. We remove this freedom by requiring
\begin{equation}
    \widetilde E(u,v,w)+\widetilde E(v,w,u)+\widetilde E(w,u,v)=0.
\end{equation}

\subsection{Symmetry group and Clebsch--Gordan maps}
\label{app:CG}

We use a rational realization of $D_3=\langle r,s\mid r^3=s^2=1,\ srs=r^{-1}\rangle$, with $r:u\mapsto v\mapsto w\mapsto u$ and $s:u\leftrightarrow w$. $D_3$ (isomorphic to $S_3$) has three irreps: two one-dimensional representations $A_1,A_2$ and one two-dimensional doublet $E$. For a permuted letter family $x=(x_u,x_v,x_w)$, the singlet and doublet coordinates are
\begin{equation}
    p_x=[x_u]+[x_v]+[x_w],\qquad (e_{x,+},e_{x,-}):
    e_{x,+}=[x_u]-2[x_v]+[x_w],\,
    e_{x,-}=[x_u]-[x_w].
    \label{eq:carrier-basis}
\end{equation}
The corresponding doublet matrices on column coordinates are
\begin{equation}
    \rho_E(r)=\frac12\begin{pmatrix}-1&-1\\3&-1\end{pmatrix},\qquad
    \rho_E(s)=\begin{pmatrix}1&0\\0&-1\end{pmatrix}.
    \label{eq:E-generators}
\end{equation}
For $A_1$, both generators act as one; for $A_2$, $r=1$ and $s=-1$. The additional parity is $\pm1$ on each irrep. Along with $A_1\otimes\rho=\rho$, the fusion rules are
\begin{equation}
    A_2\otimes A_2=A_1,\qquad A_2\otimes E=E,\qquad
    E\otimes E=A_1\oplus A_2\oplus E,
    \label{eq:fusion-rules}
\end{equation}
with parity signs multiplied independently.

In the ordered basis $(e_+e_+,e_+e_-,e_-e_+,e_-e_-)$ of $E\otimes E$, the CG embeddings are
\begin{equation}
    C^{A_1}_{EE}=\begin{pmatrix}1\\0\\0\\3\end{pmatrix},\qquad
    C^{A_2}_{EE}=\begin{pmatrix}0\\-1\\1\\0\end{pmatrix},\qquad
    C^E_{EE}=\begin{pmatrix}-1&0\\0&1\\0&1\\3&0\end{pmatrix}.
    \label{eq:CG-numeric}
\end{equation}
Their dual projections are obtained by inverting the complete four-dimensional decomposition:
\begin{equation}
\begin{pmatrix}
    (C^{A_1}_{EE})^\vee\\(C^{A_2}_{EE})^\vee\\(C^E_{EE})^\vee
\end{pmatrix}
    =\begin{pmatrix}
        1/2&0&0&1/6\\0&-1/2&1/2&0\\-1/2&0&0&1/6\\0&1/2&1/2&0
    \end{pmatrix}.
    \label{eq:CG-dual}
\end{equation}
Thus $(C^\rho)^\vee C^{\rho'}=\delta_{\rho\rho'}1_{V_\rho}$ and
$\sum_\rho C^\rho(C^\rho)^\vee=1$ for a fixed tensor product. The maps $E\to A_2\otimes E$ and $E\to E\otimes A_2$ use
\begin{equation}
\begin{pmatrix}0&-1\\3&0\end{pmatrix},
    \label{eq:mixed-CG}
\end{equation}
with its inverse as the dual projection. Products involving $A_1$, and $A_2\otimes A_2$, use the scalar or matrix identity of the appropriate dimension. These choices specify all ordered two-carrier channels.

The invariant tensor used to pair two symbol carriers is
$g^E=\operatorname{diag}(1,3)$. It is distinct from the invariant bilinear form $h^E=(g^E)^{-1}$:
\begin{equation}
    \rho_E(g)g^E\rho_E(g)^T=g^E,\qquad
    \rho_E(g)^Th^E\rho_E(g)=h^E.
    \label{eq:invariant-pairings}
\end{equation}
For one-dimensional carriers both are one. If the two carrier bases change by $T_{\mathrm F},T_{\mathrm B}$, the coefficient matrix of the invariant tensor changes as $g\mapsto T_{\mathrm F}^{-1}gT_{\mathrm B}^{-T}$.

\subsection{Two-slot constraints and irrep decomposition}
\label{app:local}

Holding every other slot fixed, write $S_{x,y}$ for the pair coefficient with logarithmic letters $x,y$ in two neighboring slots. Hexagon integrability has 26 independent equations; a row basis is given in (2.22)--(2.35) of Ref.~\cite{Caron-Huot:2019bsq}. Adding
\begin{equation}
    S_{a,b}=0,\qquad S_{a,m_u}=0,\qquad\text{and cyclic images},
    \label{eq:one-term-CA}
\end{equation}
and
\begin{equation}
\begin{split}
    S_{a,y_v}&=S_{a,y_w},\\
    S_{m_u,y_v}+S_{y_v,m_w}&=S_{m_u,y_u}+S_{y_w,m_w},\\
    S_{m_v,m_u}+S_{y_u,y_v}+S_{y_w,y_w}
    &=S_{y_u,y_w}+S_{y_w,y_v},
\end{split}
    \qquad\text{and cyclic images},
    \label{eq:other-CA}
\end{equation}
gives the 41-dimensional row space of integrability and cluster adjacency constraints. Reversed one-term relations follow using integrability. We use $\mathcal D_{\alpha\beta q}$ for this full set in all mathematical definitions.

A basis of linear equations consists of covectors on $\mathcal L_{\rm hex}^{\otimes2}$. Their values transform in the dual representation. For the full tensor, the equation space has multiplicities
\begin{equation}
    \mathcal Q\simeq
    4A_1^+\oplus3A_2^+\oplus7E^+
    \oplus3A_1^-\oplus3A_2^-\oplus7E^-.
    \label{eq:Q-content}
\end{equation}
All these irreps are self-dual. We identify each carrier with the standard rational carrier of \eqref{eq:E-generators}.

The action on the equation space $\mathcal Q$ is specified by
\begin{equation}
    \mathcal D\big(\rho_{\mathcal L}(g)\otimes\rho_{\mathcal L}(g)\big)
    =\rho_{\mathcal Q}(g)\mathcal D,
    \qquad g\in G.
    \label{eq:D-equivariance}
\end{equation}
Expressing all three legs in irrep bases gives the coordinate form of \eqref{eq:D-local-decomposition}:
\begin{equation}
    \mathcal D_{(\lambda,m,v),(\sigma,\ell,z),(\kappa,r,x)}
    =\big(\widehat{\mathcal D}_{\lambda,\sigma;\kappa}\big)_{m,\ell;r}
    \big[(C^\kappa_{\lambda,\sigma})^\vee\big]_{x;vz}.
    \label{eq:D-local-coordinates}
\end{equation}
Here $m,\ell$ label letter copies and $r$ labels equation copies; $v,z,x$ are the corresponding carrier coordinates.

An invertible change of equation basis leaves the kernel unchanged. For example, four of the equations in a basis adapted to~\eqref{eq:Q-content} are
\begin{equation}
\begin{aligned}
    &A_1^+:\quad S_{a,m_u}+S_{b,m_v}+S_{c,m_w}=0,\\
    &A_2^-:\quad S_{a,y_v}-S_{a,y_w}-S_{b,y_u}+S_{b,y_w}+S_{c,y_u}-S_{c,y_v}=0,\\
    &E^+:\quad S_{a,m_u}-2S_{b,m_v}+S_{c,m_w}=0,\qquad S_{a,m_u}-S_{c,m_w}=0.
\end{aligned}
\end{equation}
In this example the left-hand sides of the two $E^+$ equations form a column $\boldsymbol q$ in dual coordinates. Under $g\in D_3$ it transforms as $\boldsymbol q\mapsto\rho_E(g)^{-T}\boldsymbol q$. The column $g^E\boldsymbol q$ transforms in the standard coordinates of~\eqref{eq:E-generators}, as explained in Appendix~\ref{app:input-files}.

The two-letter reversal preserves the full row space of $\mathcal D$. In the adapted input basis there is a rational involution $T_{\rm rev}$ such that
\begin{equation}
    \mathcal D_{\beta\alpha q}
    =(T_{\rm rev})_{qq'}\mathcal D_{\alpha\beta q'},
    \qquad T_{\rm rev}^2=1.
    \label{eq:equation-reversal}
\end{equation}
It preserves every irrep sector, with identical multiplicity actions on the two components of each $E$ sector. The $+1$ and $-1$ eigenspaces have dimensions 15 and 26.

\subsection{NMHV prefactors and last-entry seed}
\label{app:terminal}

The prefactor space has representation content
$\mathcal P=A_1^+\oplus E^+\oplus E^-$.
The sixfold cyclic shift $\gamma:i\mapsto i+1$ cycles the two rational-letter families and acts as $[y_i]\mapsto-[y_{i+1}]$ on the logarithmic $y$ letters. A set of generators agreeing with the letter convention is $r=\gamma^4$, parity $p=\gamma^3$ and the reflection $s:i\mapsto5-i$ modulo six. Their actions on the five independent prefactors determine the group action on the seed~\eqref{eq:nmhv-seed}.

Let $e_A$ be formal vectors corresponding to the prefactors $R_A$, with $e_6=e_1-e_2+e_3-e_4+e_5$. The NMHV last-entry seed is generated by three combinations and their sixfold cyclic images \cite{Caron-Huot:2011dec,Caron-Huot:2019vjl}:
\begin{equation}
\begin{split}
    s_1={}&[b]\otimes e_1,\\
    s_2={}&([m_w]-[y_v]-[m_u])\otimes e_1,\\
    s_3={}&[m_v]\otimes(e_2+e_5+e_3+e_6)
    +([m_w]+[y_u])\otimes e_1
    +([m_u]+[y_w])\otimes e_4,\\
    \mathcal H_{\mathrm B,\rm NMHV}^{(1)}
    ={}&\operatorname{span}\{\gamma^j s_a:\ a=1,2,3,\ j=0,\ldots,5\}.
\end{split}
    \label{eq:nmhv-seed}
\end{equation}
These 18 combinations are linearly independent.

Starting from the $R$-invariant basis $\boldsymbol r_R=(R_1,\ldots,R_5)$, we change to the prefactor basis $\boldsymbol r_{\rm term}=\boldsymbol r_R T_{\rm term}$, where
\begin{equation}
    T_{\rm term}=\begin{pmatrix}
        1&0&1&2&-1\\0&1&-1&-1&2\\0&0&2&0&0\\
        1&0&-1&-2&1\\0&1&1&1&-2
    \end{pmatrix}.
    \label{eq:terminal-basis}
\end{equation}
Its columns are $R_1+R_4$, $R_2+R_5$, $R_3+R_6$,
$(R_1-R_4)-(R_3-R_6)$ and $(R_2-R_5)+(R_3-R_6)$.
Let $E_j$ denote the three cyclic evaluations in \eqref{eq:nmhv-decomposition}, and likewise for $\widetilde E_j$. In the convention $\sum_j\widetilde E_j=0$, the coefficient column in this basis is
\begin{equation}
    f_{\rm term}=\frac12(E_1,E_2,E_3,\widetilde E_1,-\widetilde E_2)^T.
    \label{eq:terminal-functions}
\end{equation}
A further change of basis decomposes these prefactor coordinates into irreps.

\section{Explicit formulas and examples}
\label{app:component-formulas}

\subsection{Forward recursion}
\label{app:forward-coordinates}

The block notation in Sec.~\ref{sec:irreps} suppresses the copy and carrier coordinates on each leg. Restoring them, we write
\begin{equation}
\begin{aligned}
    i_{w-2}&=(\rho_{w-2},c,t),&\alpha&=(\lambda,m,v),\\
    i_{w-1}&=(\rho_{w-1},b,u),&\beta&=(\sigma,\ell,z),\\
    i_w&=(\rho_w,a,s),&q&=(\kappa,r,x).
\end{aligned}
    \label{eq:forward-coordinate-labels}
\end{equation}
Here $a,b,c$ label basis copies at weights $w,w-1,w-2$, $m,\ell$ label letter copies, and $r$ labels equation copies. The remaining indices are carrier coordinates. \eqref{eq:F-block-decomposition} means
\begin{equation}
    F^{(w)}_{(\rho_{w-1},b,u),(\sigma,\ell,z),(\rho_w,a,s)}
    =\big(\widehat F^{(w)}_{\rho_{w-1},\sigma;\rho_w}\big)_{b,\ell,a}
    \big(C^{\rho_w}_{\rho_{w-1},\sigma}\big)_{uz;s}.
    \label{eq:F-block-decomposition-coordinates}
\end{equation}
Thus $\widehat F$ is a rank-three tensor on the copy spaces, just as $F$ is a rank-three tensor on the full spaces.

Together with the decomposition~\eqref{eq:D-local-coordinates} of $\mathcal D$, this gives the substitution in \eqref{eq:F-substituted}. The resulting CG contraction is reduced by \eqref{eq:forward-recoupling}. Restoring the four external labels suppressed in $\mathcal W^{\rm F}$, we obtain the coefficient by composing with $(C^{\rho_w}_{\rho_{w-2},\kappa})^\vee$ and taking the normalized carrier trace:
\begin{equation}
\begin{split}
    &\mathcal W^{\rm F}_{\kappa,\rho_{w-1}}
    [\rho_{w-2},\lambda,\sigma;\rho_w]\\
    &\quad\coloneqq\frac1{\dim\rho_w}\sum_{s,t,x,u,v,z}
    \big[(C^{\rho_w}_{\rho_{w-2},\kappa})^\vee\big]_{s;tx}
    \big[(C^\kappa_{\lambda,\sigma})^\vee\big]_{x;vz}
    \big(C^{\rho_{w-1}}_{\rho_{w-2},\lambda}\big)_{tv;u}
    \big(C^{\rho_w}_{\rho_{w-1},\sigma}\big)_{uz;s}.
\end{split}
    \label{eq:forward-recoupling-coordinates}
\end{equation}
All six irrep labels are fixed in this definition. Multiplying by $\widehat{\mathcal D}$ from \eqref{eq:D-local-coordinates} gives
\begin{equation}
\begin{split}
    \big(\widecheck{\mathcal D}^{\rm F}_{\lambda,\sigma;\kappa}\big)_{m,\ell;r}
    ={}&\frac1{\dim\rho_w}\sum_{s,t,x,u,v,z}
    \big[(C^{\rho_w}_{\rho_{w-2},\kappa})^\vee\big]_{s;tx}\\
    &\times\mathcal D_{(\lambda,m,v),(\sigma,\ell,z),(\kappa,r,x)}
    \big(C^{\rho_{w-1}}_{\rho_{w-2},\lambda}\big)_{tv;u}
    \big(C^{\rho_w}_{\rho_{w-1},\sigma}\big)_{uz;s}.
\end{split}
    \label{eq:Dhat-coordinates}
\end{equation}
This is the direct contraction of the two forward CG maps with $\mathcal D$, equivalent to $\mathcal W^{\rm F}\widehat{\mathcal D}$ in \eqref{eq:Dhat-definition}. The suppressed weight-$(w-2)$, intermediate and output irrep labels in $\widecheck{\mathcal D}^{\rm F}$ take the values of the adjoining forward tensors in each term of the recurrence.

Using these coefficients in \eqref{eq:F-substituted} and extracting the common CG embedding gives \eqref{eq:reduced-F-equation} in components:
\begin{equation}
    \sum_{\rho_{w-1},\lambda,\sigma}\sum_{b,m,\ell}
    \big(\widehat F^{(w-1)}_{\rho_{w-2},\lambda;\rho_{w-1}}\big)_{c,m,b}
    \big(\widehat F^{(w)}_{\rho_{w-1},\sigma;\rho_w}\big)_{b,\ell,a}
    \big(\widecheck{\mathcal D}^{\rm F}_{\lambda,\sigma;\kappa}\big)_{m,\ell;r}
    =0,
    \label{eq:reduced-F-coordinates}
\end{equation}
at fixed $(\rho_w,\rho_{w-2},\kappa,c,r,a)$. Contracting the known $\widehat F^{(w-1)}$ with $\widecheck{\mathcal D}^{\rm F}$ gives
\begin{equation}
    \widehat F^{(w)}
    =\mathop{\ker}_{(\rho_{w-1},b;\sigma,\ell)}
    \left[\sum_{\lambda,m}
    \big(\widehat F^{(w-1)}_{\rho_{w-2},\lambda;\rho_{w-1}}\big)_{c,m,b}
    \big(\widecheck{\mathcal D}^{\rm F}_{\lambda,\sigma;\kappa}\big)_{m,\ell;r}\right].
    \label{eq:reduced-F-kernel-coordinates}
\end{equation}
At fixed $\rho_w$, the rows are $(\rho_{w-2},c;\kappa,r)$ and the columns are $(\rho_{w-1},b;\sigma,\ell)$, restricted to channels containing $\rho_w$. Each kernel column is labeled by $a$; separating the channel blocks and splitting $(b,\ell)$ restores $\big(\widehat F^{(w)}_{\rho_{w-1},\sigma;\rho_w}\big)_{b,\ell,a}$.

\subsection{Backward recursion}
\label{app:backward-coordinates}

For the backward recurrence, write
\begin{equation}
\begin{aligned}
    j_w&=(\rho_w,a,s),&\alpha&=(\lambda,\ell,v),\\
    j_{w-1}&=(\rho_{w-1},b,u),&\beta&=(\sigma,m,z),\\
    j_{w-2}&=(\rho_{w-2},c,t),&q&=(\kappa,r,x).
\end{aligned}
    \label{eq:backward-coordinate-labels}
\end{equation}
The block decomposition~\eqref{eq:L-decomposition} is
\begin{equation}
    L^{(w)}_{(\rho_w,a,s),(\lambda,\ell,v),(\rho_{w-1},b,u)}
    =\big(\widehat L^{(w)}_{\rho_w;\lambda,\rho_{w-1}}\big)_{a,\ell,b}
    \big(C^{\rho_w}_{\lambda,\rho_{w-1}}\big)_{vu;s}.
    \label{eq:L-decomposition-coordinates}
\end{equation}
Substituting \eqref{eq:L-definition} twice into \eqref{eq:local-constraint} gives
\begin{equation}
    L^{(w)}_{j_w,\alpha,j_{w-1}}
    L^{(w-1)}_{j_{w-1},\beta,j_{w-2}}
    \mathcal D_{\alpha\beta q}=0.
    \label{eq:L-equation}
\end{equation}
The block decompositions of $L$ and $\mathcal D$ turn this into \eqref{eq:L-substituted}. Restoring the external labels of its recoupling coefficient gives
\begin{equation}
\begin{split}
    &\mathcal W^{\rm B}_{\kappa,\rho_{w-1}}
    [\lambda,\sigma,\rho_{w-2};\rho_w]\\
    &\quad\coloneqq\frac1{\dim\rho_w}\sum_{s,x,t,v,z,u}
    \big[(C^{\rho_w}_{\kappa,\rho_{w-2}})^\vee\big]_{s;xt}
    \big[(C^\kappa_{\lambda,\sigma})^\vee\big]_{x;vz}
    \big(C^{\rho_{w-1}}_{\sigma,\rho_{w-2}}\big)_{zt;u}
    \big(C^{\rho_w}_{\lambda,\rho_{w-1}}\big)_{vu;s}.
\end{split}
    \label{eq:backward-recoupling-coordinates}
\end{equation}
All irrep labels are fixed in this definition. Combining this coefficient with $\widehat{\mathcal D}$ gives
\begin{equation*}
    \big(\widecheck{\mathcal D}^{\rm B}_{\lambda,\sigma;\kappa}\big)_{\ell,m;r}
    =\mathcal W^{\rm B}_{\kappa,\rho_{w-1}}
    [\lambda,\sigma,\rho_{w-2};\rho_w]
    \big(\widehat{\mathcal D}_{\lambda,\sigma;\kappa}\big)_{\ell,m;r}.
\end{equation*}

Using these coefficients in \eqref{eq:L-substituted} and extracting the common CG embedding gives \eqref{eq:reduced-L-equation} in components:
\begin{equation}
    \sum_{\rho_{w-1},\lambda,\sigma}\sum_{b,\ell,m}
    \big(\widehat L^{(w)}_{\rho_w;\lambda,\rho_{w-1}}\big)_{a,\ell,b}
    \big(\widehat L^{(w-1)}_{\rho_{w-1};\sigma,\rho_{w-2}}\big)_{b,m,c}
    \big(\widecheck{\mathcal D}^{\rm B}_{\lambda,\sigma;\kappa}\big)_{\ell,m;r}=0.
    \label{eq:reduced-L-coordinates}
\end{equation}
Given $L^{(w-1)}$, the kernel prescription in ordinary coordinates is
\begin{equation}
    L^{(w)}=\mathop{\ker}_{(\alpha,j_{w-1})}
    \left[L^{(w-1)}_{j_{w-1},\beta,j_{w-2}}
    \mathcal D_{\alpha\beta q}\right].
    \label{eq:L-kernel}
\end{equation}
Its matrix has rows $(q,j_{w-2})$ and columns $(\alpha,j_{w-1})$. Each kernel column supplies a new basis symbol, whose index $j_w$ is placed first when reshaping. In multiplicity coordinates, the corresponding prescription is
\begin{equation}
    \widehat L^{(w)}=\mathop{\ker}_{(\lambda,\ell;\rho_{w-1},b)}\left[
    \sum_{\sigma,m}
    \big(\widehat L^{(w-1)}_{\rho_{w-1};\sigma,\rho_{w-2}}\big)_{b,m,c}
    \big(\widecheck{\mathcal D}^{\rm B}_{\lambda,\sigma;\kappa}\big)_{\ell,m;r}\right].
    \label{eq:reduced-L-kernel}
\end{equation}
For each output $\rho_w$, the rows of the matrix in \eqref{eq:reduced-L-kernel} are labeled by $(\kappa,r;\rho_{w-2},c)$ and its columns by $(\lambda,\ell;\rho_{w-1},b)$.
A kernel column labeled by $a$ gives $\big(\widehat L^{(w)}\big)_{a,\ell,b}$ after reshaping. The physical order of the two letters is unchanged throughout.

\subsection{Sewing}
\label{app:sewing-coordinates}

Write the forward and backward indices as $i_h=(\rho,a,u)$ and $j_k=(\rho',b,v)$. The invariant block decomposition~\eqref{eq:M-decomposition} means
\begin{equation}
    M_{(\rho,a,u),(\rho',b,v)}
    =\delta_{\rho\rho'}(\widehat M_\rho)_{ab}\,g^\rho_{uv},
    \qquad g^\rho_{uv}=(C^{\mathbf1}_{\rho,\rho})_{uv;1}.
    \label{eq:M-decomposition-coordinates}
\end{equation}
In the corresponding basis symbols this gives
\begin{equation}
    S=\sum_\rho\sum_{a,b,u,v}(\widehat M_\rho)_{ab}\,g^\rho_{uv}
    S^{(h),\rho}_{\mathrm F;a,u}\otimes S^{(k),\rho}_{\mathrm B;b,v},
    \label{eq:invariant-symbol}
\end{equation}
where the first basis is forward and the second backward. Their copy labels remain independent, including when $h=k$.

Substituting the block decompositions into \eqref{eq:seam} gives \eqref{eq:sew-substituted}. To reduce its CG contraction, the target invariant in \eqref{eq:recoupling-coefficient} can be constructed as
\begin{equation}
\begin{split}
    I_{\rho_{h-1},\kappa,\tau_{k-1}}
    ={}&(\mathbf1_{\rho_{h-1}}\otimes\Pi_{\tau_{k-1},\kappa})
    (C^\kappa_{\rho_{h-1},\tau_{k-1}}\otimes\mathbf1_\kappa)
    C^{\mathbf1}_{\kappa,\kappa},
\end{split}
    \label{eq:target-invariant}
\end{equation}
where $\Pi_{\tau_{k-1},\kappa}$ exchanges the two indicated factors. Its dual reverses these maps with the dual CG projections, so $I^\vee I=1$. Applying it to the CG contraction gives the full definition
\begin{equation}
\begin{split}
    &\mathcal W^{\rm S}_{\kappa,\rho}
    [\rho_{h-1},\lambda,\sigma;\tau_{k-1}]\\
    &\quad\coloneqq I^\vee_{\rho_{h-1},\kappa,\tau_{k-1}}
    (\mathbf1_{\rho_{h-1}}\otimes(C^\kappa_{\lambda,\sigma})^\vee\otimes\mathbf1_{\tau_{k-1}})
    (C^\rho_{\rho_{h-1},\lambda}\otimes C^\rho_{\sigma,\tau_{k-1}})
    C^{\mathbf1}_{\rho,\rho}.
\end{split}
    \label{eq:sewing-recoupling-coordinates}
\end{equation}
The coefficient depends only on the six irrep labels and the CG conventions. Combining it with $\widehat{\mathcal D}$ gives
\begin{equation*}
    \big(\widecheck{\mathcal D}^{\rm S}_{\lambda,\sigma;\kappa}\big)_{\ell,m;r}
    =\mathcal W^{\rm S}_{\kappa,\rho}
    [\rho_{h-1},\lambda,\sigma;\tau_{k-1}]
    \big(\widehat{\mathcal D}_{\lambda,\sigma;\kappa}\big)_{\ell,m;r}.
\end{equation*}

Using these coefficients in \eqref{eq:sew-substituted} and extracting the common invariant embedding gives \eqref{eq:reduced-seam} in components. With $(\rho_{h-1},c)$ and $(\tau_{k-1},e)$ labeling lower-weight forward- and backward-space copies, $(\lambda,\ell)$ and $(\sigma,m)$ letter copies, and $(\kappa,r)$ an equation copy, it reads
\begin{equation}
\begin{split}
    0={}&\sum_{\rho,\lambda,\sigma}\sum_{a,b,\ell,m}
    \big(\widehat F^{(h)}_{\rho_{h-1},\lambda;\rho}\big)_{c,\ell,a}
    (\widehat M_\rho)_{ab}
    \big(\widehat L^{(k)}_{\rho;\sigma,\tau_{k-1}}\big)_{b,m,e}
    \big(\widecheck{\mathcal D}^{\rm S}_{\lambda,\sigma;\kappa}\big)_{\ell,m;r}.
\end{split}
    \label{eq:reduced-seam-coordinates}
\end{equation}
The rows are $(\rho_{h-1},c;\kappa,r;\tau_{k-1},e)$, and the unknown columns are $(\rho,a,b)$.

\subsection{Weight-two example}
\label{app:weight-two-blocks}

Here we give the remaining details of the weight-two example in Sec.~\ref{sec:irreps}, using the same $p_x,e_{x,\pm}$ combinations and candidate ordering.

\paragraph{$\rho=E^+$.} There are six candidate columns with $E^+\subset\sigma\otimes\lambda$. The first four are $L_1=p_a\otimes e_a$, $L_2=p_a\otimes e_m$, $L_3=e_a\otimes p_a$ and $L_4=e_a\otimes p_m$, with components $L_{i,\pm}$ obtained by taking $e_{\cdot,\pm}$. The CG map in~\eqref{eq:CG-numeric} gives the two remaining columns in the $E^+\otimes E^+\to E^+$ channel,
\begin{equation}
\begin{aligned}
    L_{5,+}&=-e_{a,+}\otimes e_{a,+}+3e_{a,-}\otimes e_{a,-},&
    L_{5,-}&=e_{a,+}\otimes e_{a,-}+e_{a,-}\otimes e_{a,+},\\
    L_{6,+}&=-e_{a,+}\otimes e_{m,+}+3e_{a,-}\otimes e_{m,-},&
    L_{6,-}&=e_{a,+}\otimes e_{m,-}+e_{a,-}\otimes e_{m,+}.
\end{aligned}
    \label{eq:w2-E-candidates}
\end{equation}
The seven $E^+$ equation copies give a $7\times6$ multiplicity system. Each candidate doublet obeys this same system in both carrier components. Again omitting zero rows after row reduction, we obtain
\begin{equation}
    (\widehat F^{(1)}\widecheck{\mathcal D}^{\rm F})^{E^+}
    =\begin{pmatrix}
        6&0&0&0&-12&0\\
        0&6&0&6&0&12\\
        6&0&-6&0&0&0\\
        0&0&0&0&0&0\\
        0&0&0&0&0&0\\
        0&0&0&0&0&0\\
        0&0&0&-6&0&12
    \end{pmatrix}
    \;\xrightarrow{\ \mathrm{rref}\ }\;
    \begin{pmatrix}
        1&0&0&0&-2&0\\
        0&1&0&0&0&4\\
        0&0&1&0&-2&0\\
        0&0&0&1&0&-2
    \end{pmatrix}.
    \label{eq:w2-E-matrix}
\end{equation}
The kernel is spanned by $z=(2,0,2,0,1,0)$ and $(0,-4,0,2,0,1)$. Restoring the carriers gives two $E^+$ doublets: with the permuted families $\mathsf{d}=([a,a],[b,b],[c,c])$ and $\mathsf{q}=([b,m_u]+[c,m_u],\,[a,m_v]+[c,m_v],\,[a,m_w]+[b,m_w])$ they are proportional to
\begin{equation}
\begin{array}{ll}
    e_{\mathsf{d},+}=[a,a]-2[b,b]+[c,c],\qquad&e_{\mathsf{d},-}=[a,a]-[c,c],\\[2mm]
    e_{\mathsf{q},+}=\mathsf{q}_1-2\mathsf{q}_2+\mathsf{q}_3,&e_{\mathsf{q},-}=\mathsf{q}_1-\mathsf{q}_3.
\end{array}
    \label{eq:w2-E-doublets}
\end{equation}
For the odd sectors, define $p_y,e_{y,\pm}$ by the same combinations as $p_x,e_{x,\pm}$, with $x=(y_u,y_v,y_w)$.

\paragraph{Remaining irreps.} The two $A_2^+$ candidates are $C^{A_2}_{EE}(e_a,e_a)$ and $C^{A_2}_{EE}(e_a,e_m)$. The three equation copies give two independent rows, $(-12,0)$ and $(0,12)$. For $A_1^-$ the candidates $p_a\otimes p_y$ and $C^{A_1}_{EE}(e_a,e_y)$ give independent rows $(3,12)$ and $(12,-24)$. For $A_2^-$ only one of the three equation copies is nonzero on the single candidate $C^{A_2}_{EE}(e_a,e_y)$. Finally, for $E^-$ the seven equation copies acting on $p_a\otimes e_y$, $e_a\otimes p_y$ and $C^E_{EE}(e_a,e_y)$ give three independent rows, $(6,6,12)$, $(6,0,-12)$ and $(12,-12,0)$. All four systems have full column rank.

\subsection{Four-carrier recoupling}
\label{app:recoupling-example}

Take four $E^+$ carriers in physical order, with legs numbered $1,2,3,4$. We suppress the parity label on $V_E$ and the CG maps below. The source couples the pairs $(12)$ and $(34)$ through the same channel $\rho$:
\begin{equation}
    \big[(V_E\otimes V_E)_\rho
    \otimes(V_E\otimes V_E)_\rho\big]_{\mathbf1},
    \label{eq:sew-source-tree}
\end{equation}
whereas $\mathcal D$ first couples the middle pair $(23)$:
\begin{equation}
    \big[V_E\otimes(V_E\otimes V_E)_\kappa
    \otimes V_E\big]_{\mathbf1}.
    \label{eq:sew-target-tree}
\end{equation}
Since $E^+\otimes E^+=A_1^+\oplus A_2^+\oplus E^+$ and each channel pairs with itself into one singlet, the invariant subspace of $(V_{E^+})^{\otimes4}$ is three-dimensional. The recoupling coefficients form a change-of-basis matrix on this space.

Form three singlets $B_\rho$ from the pairing $(12)(34)$ through $\rho$, and three $B'_\kappa$ from $(14)(23)$ through $\kappa$. With components $t,l,h,s\in\{+,-\}$ on legs $1,2,3,4$, respectively, and the CG tensors of \eqref{eq:CG-numeric},
\begin{equation}
    (B_\rho)_{tlhs}=\sum_{u,v}(C^\rho_{EE})_{tl;u}\,(C^\rho_{EE})_{hs;v}\,g^\rho_{uv},
    \qquad
    (B'_\kappa)_{tlhs}=\sum_{u,v}(C^\kappa_{EE})_{ts;u}\,(C^\kappa_{EE})_{lh;v}\,g^\kappa_{uv},
    \label{eq:E4-two-bases}
\end{equation}
where $g^{A_1}=g^{A_2}=1$, $g^E=\operatorname{diag}(1,3)$ as in \eqref{eq:invariant-pairings}, and the carrier indices $u,v$ are absent for one-dimensional irreps. Writing each singlet as a $4\times4$ matrix, with rows indexed by $(t,l)$ and columns by $(h,s)$, both in the order ${++},{+-},{-+},{--}$, the source-coupled basis is
\begin{equation}
    B_{A_1^+}=
    \begin{pmatrix}
        1&0&0&3\\ 0&0&0&0\\ 0&0&0&0\\ 3&0&0&9
    \end{pmatrix},
    \quad
    B_{A_2^+}=
    \begin{pmatrix}
        0&0&0&0\\ 0&1&-1&0\\ 0&-1&1&0\\ 0&0&0&0
    \end{pmatrix},
    \quad
    B_{E^+}=
    \begin{pmatrix}
        1&0&0&-3\\ 0&3&3&0\\ 0&3&3&0\\ -3&0&0&9
    \end{pmatrix},
    \label{eq:E4-source-basis}
\end{equation}
and, in the same physical row-column order, the target-coupled basis is
\begin{equation}
    B'_{A_1^+}=
    \begin{pmatrix}
        1&0&0&0\\ 0&0&3&0\\ 0&3&0&0\\ 0&0&0&9
    \end{pmatrix},
    \quad
    B'_{A_2^+}=
    \begin{pmatrix}
        0&0&0&1\\ 0&-1&0&0\\ 0&0&-1&0\\ 1&0&0&0
    \end{pmatrix},
    \quad
    B'_{E^+}=
    \begin{pmatrix}
        1&0&0&3\\ 0&3&-3&0\\ 0&-3&3&0\\ 3&0&0&9
    \end{pmatrix}.
    \label{eq:E4-target-basis}
\end{equation}
To find the change of basis, write
\begin{equation}
    B_\rho=\sum_\kappa B'_\kappa\,\mathsf C_{\kappa\rho}.
    \label{eq:E4-expansion}
\end{equation}
With the bases written as $4\times4$ matrices, \eqref{eq:E4-expansion} is a matrix identity, one scalar equation per entry. Take $\rho=A_1^+$: the entries $({++}|{++})$, $({++}|{--})$ and $({+-}|{+-})$ of \eqref{eq:E4-source-basis} and~\eqref{eq:E4-target-basis} give the system
\begin{equation}
\begin{array}{l@{\quad}l}
    ({++}|{++}):& 1=\mathsf C_{A_1^+\!,A_1^+}+\mathsf C_{E^+\!,A_1^+},\\[2pt]
    ({++}|{--}):& 3=\mathsf C_{A_2^+\!,A_1^+}+3\,\mathsf C_{E^+\!,A_1^+},\\[2pt]
    ({+-}|{+-}):& 0=-\mathsf C_{A_2^+\!,A_1^+}+3\,\mathsf C_{E^+\!,A_1^+},
\end{array}
    \label{eq:E4-column-one}
\end{equation}
hence $\mathsf C_{E^+\!,A_1^+}=1/2$, $\mathsf C_{A_2^+\!,A_1^+}=3/2$ and $\mathsf C_{A_1^+\!,A_1^+}=1/2$. Solving the remaining columns similarly yields (with row and column order $A_1^+,A_2^+,E^+$)
\begin{equation}
    \mathsf C=
    \begin{pmatrix}
        1/2&-1/6&1\\3/2&-1/2&-3\\1/2&1/6&0
    \end{pmatrix},
    \qquad \det\mathsf C=1.
    \label{eq:E4-recoupling}
\end{equation}
This rational matrix relates the two bases of the same three-dimensional invariant subspace.

The same coefficients can be extracted by dual contraction. Dual vectors $B^\vee_\rho,B'^\vee_\kappa$ are built from the dual CG maps of \eqref{eq:CG-dual} and the dual singlets $(g^{A_1})^\vee=(g^{A_2})^\vee=1$, $(g^E)^\vee=\operatorname{diag}(1/2,1/6)$ read from the first row of \eqref{eq:CG-dual}. Channel orthogonality, $(C^\rho)^\vee C^{\rho'}=\delta_{\rho\rho'}1_{V_\rho}$, gives
$B^\vee_\rho B_{\rho'}=\delta_{\rho\rho'}$ and $B'^\vee_\kappa B'_{\kappa'}=\delta_{\kappa\kappa'}$, hence $\mathsf C_{\kappa\rho}=B'^\vee_\kappa B_\rho$.

These entries give $\mathcal W^{\rm S}_{\kappa,\rho}[E,E,E;E]$ in \eqref{eq:sewing-recoupling-coordinates}. The two source CG maps build $(C^\rho_{EE}\otimes C^\rho_{EE})C^{\mathbf1}_{\rho\rho}=B_\rho$, while contracting a target basis vector on legs $(23)$ with the letter projector returns the embedding~\eqref{eq:target-invariant},
\begin{equation}
    \big(\mathbf1_E\otimes(C^\kappa_{EE})^\vee\otimes\mathbf1_E\big)\,B'_{\kappa'}
    =\delta_{\kappa\kappa'}\,I_{E\kappa E},
    \label{eq:E4-projection}
\end{equation}
by the dual CG identity. Substituting the expansion~\eqref{eq:E4-expansion} therefore gives
\begin{equation}
    \mathcal W^{\rm S}_{\kappa,\rho}[E,E,E;E]
    =I^\vee_{E\kappa E}\big(\mathbf1_E\otimes(C^\kappa_{EE})^\vee\otimes\mathbf1_E\big)B_\rho
    =\mathsf C_{\kappa\rho}\,I^\vee_{E\kappa E}I_{E\kappa E}
    =\mathsf C_{\kappa\rho},
    \label{eq:E4-W-equals-C}
\end{equation}
with all carriers parity-even. For completeness, the embeddings of \eqref{eq:target-invariant} in the pair basis of legs $(14)$ are $I_{EA_1^+E}=(1,0,0,3)$, $I_{EA_2^+E}=(0,-1,1,0)$ and $I_{EEE}=(-1,0,0,3)\oplus(0,3,3,0)$, the two summands being the $\kappa$ carrier components. Their duals are $(1/2,0,0,1/6)$, $(0,-1/2,1/2,0)$ and $(-1/4,0,0,1/12)\oplus(0,1/12,1/12,0)$, each pair satisfying $I^\vee I=1$.

A source singlet in channel $\rho$ enters the target row labeled by $\kappa$ with weight $\mathsf C_{\kappa\rho}$. In particular, the $A_1^+$ source pairing contributes to all three target pairings with relative weights $(1/2,3/2,1/2)^T$. The reduced sewing equations~\eqref{eq:reduced-seam} therefore couple the three source sectors. In the forward recursion, each output irrep gives an independent kernel.

\section{Computational details}
\label{app:computation}

\subsection{Space dimensions and system sizes}

Table~\ref{tab:backward-dimensions} gives backward dimensions for the two last-entry seeds. The parity-even and parity-odd columns include all dihedral irreps and their carrier dimensions. These are spaces available for sewing; no first-entry or physical-limit condition has been imposed on them.

\begin{table}[!htbp]
    \centering\footnotesize
    \begin{tabular}{rrrrrrr}
        \toprule
        &\multicolumn{3}{c}{MHV}&\multicolumn{3}{c}{NMHV}\\
        \cmidrule(lr){2-4}\cmidrule(lr){5-7}
        $w$&Even&Odd&Total&Even&Odd&Total\\
        \midrule
        1&3&3&6&9&9&18\\
        2&15&10&25&30&28&58\\
        3&43&40&83&83&83&166\\
        4&132&117&249&228&222&450\\
        5&356&340&696&586&585&1171\\
        6&953&905&1858&1489&1474&2963\\
        7&2430&2365&4795&3672&3667&7339\\
        8&6109&5959&12068&8961&8922&17883\\
        9&15010&14779&29789&21518&21497&43015\\
        10&36444&35975&72419&51248&51148&102396\\
        \bottomrule
    \end{tabular}
    \caption{Backward-space dimensions with the MHV and joint NMHV last-entry seeds and internal cluster adjacency. Even and odd columns include all dihedral irreps and their carrier dimensions.}
    \label{tab:backward-dimensions}
\end{table}

For the weight-eight forward recursion, we compare the two constructions using the same weight-seven input and the full 41-row condition tensor $\mathcal D$. The original $4018\times1656$ system splits into six systems in multiplicity coordinates, the largest of which is $682\times339$. Both constructions give a space of dimension 340. See Appendix~\ref{app:input-files} for the smaller system used at higher weights.

The form-factor tail spaces are the antipodal images defined in~\eqref{eq:ff-image-space}. Table~\ref{tab:ff-image-counts} gives their $D_3$ multiplicities after all dependencies of the pullback have been removed.

\begin{table}[!htbp]
    \centering\small
    \setlength{\tabcolsep}{4pt}
    \begin{tabular}{@{}rrrrr@{\qquad}rrrrr@{}}
        \toprule
        Weight & $m_{A_1}$ & $m_{A_2}$ & $m_E$ & Dimension
        & Weight & $m_{A_1}$ & $m_{A_2}$ & $m_E$ & Dimension\\
        \midrule
        1  & 1   & 0   & 1   & 3
        & 11 & 289       & 214       & 501        & $1505$\\
        2  & 2   & 0   & 2   & 6
        & 12 & 481       & 371       & 850        & $2552$\\
        3  & 3   & 1   & 4   & 12
        & 13 & 800       & 623       & $1422$   & $4267$\\
        4  & 6   & 2   & 8   & 24
        & 14 & $1311$  & $1041$  & $2349$   & $7050$\\
        5  & 10  & 5   & 15  & 45
        & 15 & $2136$  & $1706$  & $3835$   & $11512$\\
        6  & 19  & 10  & 28  & 85
        & 16 & $3438$  & $2769$  & $6203$   & $18613$\\
        7  & 32  & 19  & 52  & 155
        & 17 & $5508$  & $4439$  & $9940$   & $29827$\\
        8  & 57  & 37  & 94  & 282
        & 18 & $8754$  & $7061$  & $15801$  & $47417$\\
        9  & 100 & 68  & 166 & 500
        & 19 & $13837$ & $11127$ & $24958$  & $74880$\\
        10 & 169 & 122 & 292 & 875
        &    &           &           &            &           \\
        \bottomrule
    \end{tabular}
    \caption{$D_3$ multiplicities of the antipodal image spaces
        $\mathcal H_{\mathrm B,\mathrm{ff}}^{(w)}$.
        Here $m_\rho$ counts copies of $V_\rho$; the dimension is
        $m_{A_1}+m_{A_2}+2m_E$.}
    \label{tab:ff-image-counts}
\end{table}

\subsection{Input files and preprocessing}
\label{app:input-files}

The implementation stores the condition tensor $\mathcal D$ in
\nolinkurl{dlogmat_full_ca_pd3.wxf}, with axes $(\alpha,\beta,q)$ of dimensions $(9,9,41)$. The letter axes are ordered as in \eqref{eq:alphabet}; the equation axis is irrep adapted. Associated basis and block files specify its change from the original equation rows.

The input arrays use dual coordinates for each equation doublet, as in the example in Appendix~\ref{app:local}. The column of equation values transforms by $\rho_E(g)^{-T}$. The matrix $h^E$ maps standard carrier coordinates to dual coordinates, and $g^E$ converts them back. We account for this change of basis in the CG projections. An equation covector acts on its argument by evaluation, with no further factor of $g^E$.

We use the equivalence noted in Sec.~\ref{sec:irreps} to simplify the high-weight forward recursion. For computational convenience, we supplement the extended Steinmann relations with $S_{a,m_u}=0$ and its cyclic images. The 26 integrability equations and the six one-term cluster adjacency relations in \eqref{eq:one-term-CA} then give 32 equations in total. The backward recursion and sewing use all 41 equations of $\mathcal D$.

The 18-dimensional seed~\eqref{eq:nmhv-seed} is converted to the prefactor coordinates of \eqref{eq:terminal-basis} before normalization. Denominators are cleared and a common numerator divisor removed jointly for all carrier components of each irrep copy. Only then are the prefactor irrep coordinates and reduced CG coefficients extracted.
\subsection{OPE coordinates and matching}
\label{app:ope-matching}

For the hexagon OPE we use the parametrization
\begin{equation}
\begin{gathered}
    T=e^{-\tau},\quad S=e^\sigma,\quad F_\phi=e^{i\phi},\qquad
    D_0=1+S^2+(F_\phi+F_\phi^{-1})ST+T^2,\\
    u=\frac1{D_0},\qquad
    v=\frac{S^2}{(1+T^2)D_0},\qquad
    w=\frac{T^2}{1+T^2},\\
    \sqrt{\Delta}=\frac{(F_\phi-F_\phi^{-1})ST}{(1+T^2)D_0}.
\end{gathered}
    \label{eq:OPE-variables}
\end{equation}
We expand the differential recursion at small $T$ with $S$ and $F_\phi$ fixed and then in $x=S$ for MHV or $x=1/S$ for NMHV. At each positive weight, only the logarithmic dependence of the $T^0x^0$ boundary term is needed at symbol level. The recursion then determines the power corrections, including their nonlogarithmic terms. For NMHV, we expand the rational $R$-invariant prefactors together with the coefficient functions. We match the resulting coefficients to the BDS-like OPE predictions with terms proportional to positive-weight periods omitted. Table~\ref{tab:OPE-truncations} gives the truncation orders used at nine, ten and eleven loops.

For the form factor, the corresponding parametrization is~\cite{Dixon:2022rse}
\begin{equation}
    \xi_1=\frac1{1+S^2+T^2},\qquad
    \xi_2=\frac{T^2}{1+T^2},\qquad
    \xi_3=\frac{S^2}{(1+T^2)(1+S^2+T^2)}.
    \label{eq:ff-OPE-variables}
\end{equation}
Here $T\to0$ approaches $\xi_2=0$. The LL and NLL labels refer to the $T^2\log^{L-1}T$ and $T^2\log^{L-2}T$ terms of the remainder before conversion to the BDS-like normalization. We convert the form-factor OPE input to this normalization as described in Sec.~\ref{sec:ff-determination}.

\subsection{Exact arithmetic and verification}
\label{app:exact-arithmetic}

We use \texttt{SparseRREF} for sparse exact linear algebra~\cite{sparserref}, solving large systems over finite fields and reconstructing rational coefficients. In the forward and backward recursions, a matrix height bound certifies the rational reconstruction, and the modular rank gives an upper bound on the dimension of each kernel over $\mathbb Q$.

For collinear and multi-Regge matching, we contract the symbol slots with pseudorandom vectors over $\mathbb F_p$ to avoid expanding the symbols into words. For $w\leq22$ and $p>2\times10^9$, the Schwartz--Zippel lemma bounds the probability of missing a nonzero residual in 32 independent uniform tests over $\mathbb F_p^\times$ by $10^{-250}$.

Full column rank of the sampled system modulo a good prime implies that the physical constraints admit at most one rational solution within the ansatz. We check the reconstructed coefficients against the solutions obtained modulo two additional primes.

To compare different splits, we use the recurrence tensors to express the symbols in a common basis. At eleven loops we store both rational solutions at $14|8$. The MHV and NMHV coefficient matrices in these bases have $8907914$ and $13175238$ nonzero entries, respectively, with maximum coefficient heights of $198$ and $230$ bits. Chinese remaindering used seven primes for MHV and fifteen for NMHV, giving moduli of $421$ and $465$ bits, respectively.

We also checked the solutions against a larger set of OPE data modulo two primes. For each prime, all $2730$ MHV and $4416$ NMHV equations were satisfied. These counts include the equations used to fix the symbols.

The fixed data admit small, independent checks before a high-weight run. The rational CG maps satisfy their intertwining and duality identities. The 41-dimensional row space of $\mathcal D$ is stable under the letter reversal~\eqref{eq:equation-reversal}; its reversal matrix squares to the identity. The weight-two singlet kernel~\eqref{eq:w2-kernel} and the one-loop matrix~\eqref{eq:E1-matrix} satisfy all 41 equations of $\mathcal D$. The recoupling example~\eqref{eq:E4-recoupling} reconstructs all four-carrier components exactly. These tests check conventions and contraction order independently of the size of the eventual symbol spaces.

\subsection{Benchmark setup and results}
\label{app:benchmarks}

Both implementations in Fig.~\ref{fig:benchmark} use the 32 forward constraints of Appendix~\ref{app:input-files} and the same sparse elimination algorithm. The baseline constructs the full recurrence tensors and transposes the kernel in place. Both codes cache modular data on disk and bound the memory used for Chinese remainder reconstruction. We used 128 threads on dual-socket nodes with 128 physical cores (AMD EPYC 9554 at 3.1 GHz). The times in Table~\ref{tab:scaling-data} include computation, reconstruction and required I/O. For the irrep calculation we sum the active intervals of the completed stages. We report the process high-water mark for the baseline and the weight-19 irrep run. For the other irrep runs we report the largest resident memory recorded in the stage samples.

\begin{table}[t]
    \centering\small
    \begin{tabular}{rrrrr}
        \toprule
        & \multicolumn{2}{c}{Time (s)} & \multicolumn{2}{c}{Memory (GiB)}\\
        $w$ & Baseline & Irrep & Baseline & Irrep\\
        \midrule
        13 & $11.685$ & $5.66$ & $7.112$ & $0.698$\\
        14 & $50.795$ & $18.75$ & $18.161$ & $1.530$\\
        15 & $331.682$ & $69.95$ & $47.745$ & $4.570$\\
        16 & $2359.536$ & $272.86$ & $159.409$ & $14.960$\\
        17 & $20784.159$ & $1163.72$ & $616.125$ & $47.120$\\
        18 & --- & $5476.19$ & --- & $137.640$\\
        19 & --- & $\sim33104\;\text{(estimate)}$ & --- & $477.610$\\
        \bottomrule
    \end{tabular}
    \caption{Forward-construction costs used in Fig.~\ref{fig:benchmark}. The weight-19 irrep runtime is estimated; dashes mark unreported runs.}
    \label{tab:scaling-data}
\end{table}

At weight seventeen, the baseline stores $968155757$ nonzero coefficients and the irrep recurrence stores $171950436$. The growth factors in Sec.~\ref{sec:construction} come from log-linear fits to the time and memory data at weights thirteen through seventeen. We estimate the weight-19 runtime by applying the speedup observed at weight 18 to the Chinese remainder reconstruction stage alone.

Table~\ref{tab:local-benchmarks} separates two tests: carrier versus direct multiplicity construction at weight eight, and seam assembly without versus with intermediate row reduction. Both seam calculations use irrep coordinates.
\begin{table}[t]
    \centering\small
    \begin{tabular}{lrr}
        \toprule
        Test & Reference & Reduced\\
        \midrule
        \multicolumn{3}{l}{\textit{Weight-eight forward: carrier / multiplicity construction}}\\
        Largest system & $4018\times1656$ & $682\times339$\\
        Median time (ms) & $44.305$ & $10.528$\\
        Peak RSS (MiB) & $22.266$ & $9.594$\\
        \midrule
        \multicolumn{3}{l}{\textit{Six-loop NMHV seam: without / with intermediate row reduction}}\\
        $11|1$ peak RSS (MiB) & $169.64$ & $65.85$\\
        $10|2$ peak RSS (MiB) & $285.23$ & $73.53$\\
        \bottomrule
    \end{tabular}
    \caption{Two distinct computational comparisons. The weight-eight test uses matched inputs, the complete condition tensor $\mathcal D$ and medians over five runs, including restoration of the carrier output. The seam tests use irrep coordinates in both implementations.}
    \label{tab:local-benchmarks}
\end{table}

\bibliographystyle{JHEP}
\bibliography{references}

\providecommand{\href}[2]{#2}\begingroup\raggedright\begin{thebibliography}{10}

\bibitem{Alday:2007hr}
L.~F. Alday and J.~M. Maldacena, {\it {Gluon scattering amplitudes at strong
  coupling}},  {\em JHEP} {\bf 06} (2007) 064,
  [\href{http://arxiv.org/abs/0705.0303}{{\tt arXiv:0705.0303}}].

\bibitem{Drummond:2007aua}
J.~M. Drummond, G.~P. Korchemsky, and E.~Sokatchev, {\it {Conformal properties
  of four-gluon planar amplitudes and Wilson loops}},  {\em Nucl. Phys. B} {\bf
  795} (2008) 385--408, [\href{http://arxiv.org/abs/0707.0243}{{\tt
  arXiv:0707.0243}}].

\bibitem{Brandhuber:2007yx}
A.~Brandhuber, P.~Heslop, and G.~Travaglini, {\it {MHV amplitudes in N=4 super
  Yang-Mills and Wilson loops}},  {\em Nucl. Phys. B} {\bf 794} (2008)
  231--243, [\href{http://arxiv.org/abs/0707.1153}{{\tt arXiv:0707.1153}}].

\bibitem{Drummond:2007cf}
J.~M. Drummond, J.~Henn, G.~P. Korchemsky, and E.~Sokatchev, {\it {On planar
  gluon amplitudes/Wilson loops duality}},  {\em Nucl. Phys. B} {\bf 795}
  (2008) 52--68, [\href{http://arxiv.org/abs/0709.2368}{{\tt
  arXiv:0709.2368}}].

\bibitem{Drummond:2007bm}
J.~M. Drummond, J.~Henn, G.~P. Korchemsky, and E.~Sokatchev, {\it {The hexagon
  Wilson loop and the BDS ansatz for the six-gluon amplitude}},  {\em Phys.
  Lett. B} {\bf 662} (2008) 456--460,
  [\href{http://arxiv.org/abs/0712.4138}{{\tt arXiv:0712.4138}}].

\bibitem{Bern:2008ap}
Z.~Bern, L.~J. Dixon, D.~A. Kosower, R.~Roiban, M.~Spradlin, C.~Vergu, and
  A.~Volovich, {\it {The Two-Loop Six-Gluon MHV Amplitude in Maximally
  Supersymmetric Yang-Mills Theory}},  {\em Phys. Rev. D} {\bf 78} (2008)
  045007, [\href{http://arxiv.org/abs/0803.1465}{{\tt arXiv:0803.1465}}].

\bibitem{Drummond:2008aq}
J.~M. Drummond, J.~Henn, G.~P. Korchemsky, and E.~Sokatchev, {\it {Hexagon
  Wilson loop = six-gluon MHV amplitude}},  {\em Nucl. Phys. B} {\bf 815}
  (2009) 142--173, [\href{http://arxiv.org/abs/0803.1466}{{\tt
  arXiv:0803.1466}}].

\bibitem{Caron-Huot:2010ryg}
S.~Caron-Huot, {\it {Notes on the scattering amplitude / Wilson loop duality}},
   {\em JHEP} {\bf 07} (2011) 058, [\href{http://arxiv.org/abs/1010.1167}{{\tt
  arXiv:1010.1167}}].

\bibitem{Drummond:2007au}
J.~M. Drummond, J.~Henn, G.~P. Korchemsky, and E.~Sokatchev, {\it {Conformal
  Ward identities for Wilson loops and a test of the duality with gluon
  amplitudes}},  {\em Nucl. Phys. B} {\bf 826} (2010) 337--364,
  [\href{http://arxiv.org/abs/0712.1223}{{\tt arXiv:0712.1223}}].

\bibitem{Drummond:2008vq}
J.~M. Drummond, J.~Henn, G.~P. Korchemsky, and E.~Sokatchev, {\it {Dual
  superconformal symmetry of scattering amplitudes in N=4 super-Yang-Mills
  theory}},  {\em Nucl. Phys. B} {\bf 828} (2010) 317--374,
  [\href{http://arxiv.org/abs/0807.1095}{{\tt arXiv:0807.1095}}].

\bibitem{Brandhuber:2008pf}
A.~Brandhuber, P.~Heslop, and G.~Travaglini, {\it {A Note on dual
  superconformal symmetry of the N=4 super Yang-Mills S-matrix}},  {\em Phys.
  Rev. D} {\bf 78} (2008) 125005, [\href{http://arxiv.org/abs/0807.4097}{{\tt
  arXiv:0807.4097}}].

\bibitem{Drummond:2009fd}
J.~M. Drummond, J.~M. Henn, and J.~Plefka, {\it {Yangian symmetry of scattering
  amplitudes in N=4 super Yang-Mills theory}},  {\em JHEP} {\bf 05} (2009) 046,
  [\href{http://arxiv.org/abs/0902.2987}{{\tt arXiv:0902.2987}}].

\bibitem{Korchemsky:2010ut}
G.~P. Korchemsky and E.~Sokatchev, {\it {Superconformal invariants for
  scattering amplitudes in N=4 SYM theory}},  {\em Nucl. Phys. B} {\bf 839}
  (2010) 377--419, [\href{http://arxiv.org/abs/1002.4625}{{\tt
  arXiv:1002.4625}}].

\bibitem{Drummond:2010qh}
J.~M. Drummond and L.~Ferro, {\it {Yangians, Grassmannians and T-duality}},
  {\em JHEP} {\bf 07} (2010) 027, [\href{http://arxiv.org/abs/1001.3348}{{\tt
  arXiv:1001.3348}}].

\bibitem{Caron-Huot:2011zgw}
S.~Caron-Huot, {\it {Superconformal symmetry and two-loop amplitudes in planar
  N=4 super Yang-Mills}},  {\em JHEP} {\bf 12} (2011) 066,
  [\href{http://arxiv.org/abs/1105.5606}{{\tt arXiv:1105.5606}}].

\bibitem{Caron-Huot:2011dec}
S.~Caron-Huot and S.~He, {\it {Jumpstarting the All-Loop S-Matrix of Planar N=4
  Super Yang-Mills}},  {\em JHEP} {\bf 07} (2012) 174,
  [\href{http://arxiv.org/abs/1112.1060}{{\tt arXiv:1112.1060}}].

\bibitem{Bullimore:2011kg}
M.~Bullimore and D.~Skinner, {\it {Descent Equations for Superamplitudes}},
  \href{http://arxiv.org/abs/1112.1056}{{\tt arXiv:1112.1056}}.

\bibitem{Goncharov:1998kja}
A.~B. Goncharov, {\it {Multiple polylogarithms, cyclotomy and modular
  complexes}},  {\em Math. Res. Lett.} {\bf 5} (1998) 497--516,
  [\href{http://arxiv.org/abs/1105.2076}{{\tt arXiv:1105.2076}}].

\bibitem{Goncharov:2001iea}
A.~B. Goncharov, {\it {Multiple polylogarithms and mixed Tate motives}},
  \href{http://arxiv.org/abs/math/0103059}{{\tt math/0103059}}.

\bibitem{Brown:2009qja}
F.~C.~S. Brown, {\it {Multiple zeta values and periods of moduli spaces
  $\overline{\mathfrak{M}}_{0,n}$}},  {\em Annales Sci. Ecole Norm. Sup.} {\bf
  42} (2009) 371--489, [\href{http://arxiv.org/abs/math/0606419}{{\tt
  math/0606419}}].

\bibitem{Goncharov:2010jf}
A.~B. Goncharov, M.~Spradlin, C.~Vergu, and A.~Volovich, {\it {Classical
  Polylogarithms for Amplitudes and Wilson Loops}},  {\em Phys. Rev. Lett.}
  {\bf 105} (2010) 151605, [\href{http://arxiv.org/abs/1006.5703}{{\tt
  arXiv:1006.5703}}].

\bibitem{Duhr:2012fh}
C.~Duhr, {\it {Hopf algebras, coproducts and symbols: an application to Higgs
  boson amplitudes}},  {\em JHEP} {\bf 08} (2012) 043,
  [\href{http://arxiv.org/abs/1203.0454}{{\tt arXiv:1203.0454}}].

\bibitem{Golden:2013xva}
J.~Golden, A.~B. Goncharov, M.~Spradlin, C.~Vergu, and A.~Volovich, {\it
  {Motivic Amplitudes and Cluster Coordinates}},  {\em JHEP} {\bf 01} (2014)
  091, [\href{http://arxiv.org/abs/1305.1617}{{\tt arXiv:1305.1617}}].

\bibitem{Dixon:2011pw}
L.~J. Dixon, J.~M. Drummond, and J.~M. Henn, {\it {Bootstrapping the three-loop
  hexagon}},  {\em JHEP} {\bf 11} (2011) 023,
  [\href{http://arxiv.org/abs/1108.4461}{{\tt arXiv:1108.4461}}].

\bibitem{Dixon:2013eka}
L.~J. Dixon, J.~M. Drummond, M.~von Hippel, and J.~Pennington, {\it {Hexagon
  functions and the three-loop remainder function}},  {\em JHEP} {\bf 12}
  (2013) 049, [\href{http://arxiv.org/abs/1308.2276}{{\tt arXiv:1308.2276}}].

\bibitem{Caron-Huot:2016owq}
S.~Caron-Huot, L.~J. Dixon, A.~McLeod, and M.~von Hippel, {\it {Bootstrapping a
  Five-Loop Amplitude Using Steinmann Relations}},  {\em Phys. Rev. Lett.} {\bf
  117} (2016), no.~24 241601, [\href{http://arxiv.org/abs/1609.00669}{{\tt
  arXiv:1609.00669}}].

\bibitem{Drummond:2017ssj}
J.~Drummond, J.~Foster, and {\"O}.~G{\"u}rdo{\u{g}}an, {\it {Cluster Adjacency
  Properties of Scattering Amplitudes in $N=4$ Supersymmetric Yang-Mills
  Theory}},  {\em Phys. Rev. Lett.} {\bf 120} (2018), no.~16 161601,
  [\href{http://arxiv.org/abs/1710.10953}{{\tt arXiv:1710.10953}}].

\bibitem{Caron-Huot:2019bsq}
S.~Caron-Huot, L.~J. Dixon, F.~Dulat, M.~von Hippel, A.~J. McLeod, and
  G.~Papathanasiou, {\it {The Cosmic Galois Group and Extended Steinmann
  Relations for Planar $\mathcal{N} = 4$ SYM Amplitudes}},  {\em JHEP} {\bf 09}
  (2019) 061, [\href{http://arxiv.org/abs/1906.07116}{{\tt arXiv:1906.07116}}].

\bibitem{Caron-Huot:2019vjl}
S.~Caron-Huot, L.~J. Dixon, F.~Dulat, M.~von Hippel, A.~J. McLeod, and
  G.~Papathanasiou, {\it {Six-Gluon amplitudes in planar $ \mathcal{N} $ = 4
  super-Yang-Mills theory at six and seven loops}},  {\em JHEP} {\bf 08} (2019)
  016, [\href{http://arxiv.org/abs/1903.10890}{{\tt arXiv:1903.10890}}].

\bibitem{Dixon:2023kop}
L.~J. Dixon and Y.-T. Liu, {\it {An eight loop amplitude via antipodal
  duality}},  {\em JHEP} {\bf 09} (2023) 098,
  [\href{http://arxiv.org/abs/2308.08199}{{\tt arXiv:2308.08199}}].

\bibitem{Dixon:2021tdw}
L.~J. Dixon, {\"O}.~G{\"u}rdo{\u{g}}an, A.~J. McLeod, and M.~Wilhelm, {\it
  {Folding Amplitudes into Form Factors: An Antipodal Duality}},  {\em Phys.
  Rev. Lett.} {\bf 128} (2022), no.~11 111602,
  [\href{http://arxiv.org/abs/2112.06243}{{\tt arXiv:2112.06243}}].

\bibitem{Dixon:2022rse}
L.~J. Dixon, {\"O}.~G{\"u}rdo{\u{g}}an, A.~J. McLeod, and M.~Wilhelm, {\it
  {Bootstrapping a stress-tensor form factor through eight loops}},  {\em JHEP}
  {\bf 07} (2022) 153, [\href{http://arxiv.org/abs/2204.11901}{{\tt
  arXiv:2204.11901}}].

\bibitem{SevenLoopNMHV}
L.~J. Dixon and F.~Dulat, {\it {The Seven-Loop Six-Gluon NMHV Amplitude in
  Planar $\mathcal N=4$ Super-Yang--Mills Theory}},
  \href{http://arxiv.org/abs/2612.16365}{{\tt arXiv:2612.16365}}.

\bibitem{NineLoopData}
S.~He, J.~Jing, and X.~Li, ``{The Symbols of Six-Gluon MHV Amplitudes through
  Nine Loops}.'' \href{https://zenodo.org/records/22800071}{Zenodo, version 1},
  2026.

\bibitem{AnthropicNineLoops}
M.~von Hippel, ``{Yes, Claude can do Nine Loops}.''
  \href{https://www.anthropic.com/research/yes-claude-can-do-nine-loops}{Anthropic
  research announcement}, 2026.
\newblock September 25, 2026; with an addendum by Lance J. Dixon and links to
  result data.

\bibitem{He:2025tyv}
S.~He, X.~Jiang, X.~Li, and J.~Liu, {\it {Heptagon Symbols at Five Loops and
  All-Loop Sequences}},  \href{http://arxiv.org/abs/2511.09669}{{\tt
  arXiv:2511.09669}}.

\bibitem{Dixon:2022xqh}
L.~J. Dixon, {\"O}.~G{\"u}rdo{\u{g}}an, Y.-T. Liu, A.~J. McLeod, and
  M.~Wilhelm, {\it {Antipodal Self-Duality for a Four-Particle Form Factor}},
  {\em Phys. Rev. Lett.} {\bf 130} (2023), no.~11 111601,
  [\href{http://arxiv.org/abs/2212.02410}{{\tt arXiv:2212.02410}}].

\bibitem{He:2026ddp}
S.~He, J.~Liu, and Q.~Yang, {\it {Bootstrapping the Four-Point NMHV
  Stress-Tensor Form Factor}},  \href{http://arxiv.org/abs/2605.28955}{{\tt
  arXiv:2605.28955}}.

\bibitem{Basso:2024hlx}
B.~Basso, L.~J. Dixon, and A.~G. Tumanov, {\it {The three-point form factor of
  Tr {\ensuremath{\phi}}$^{3}$ to six loops}},  {\em JHEP} {\bf 02} (2025) 034,
  [\href{http://arxiv.org/abs/2410.22402}{{\tt arXiv:2410.22402}}].

\bibitem{Dixon:2016nkn}
L.~J. Dixon, J.~Drummond, T.~Harrington, A.~J. McLeod, G.~Papathanasiou, and
  M.~Spradlin, {\it {Heptagons from the Steinmann Cluster Bootstrap}},  {\em
  JHEP} {\bf 02} (2017) 137, [\href{http://arxiv.org/abs/1612.08976}{{\tt
  arXiv:1612.08976}}].

\bibitem{sparserref}
Z.~Li, ``{SparseRREF}: Exact sparse reduced row echelon form in {C++}.''
  Computer software, version 0.4.0,
  \href{https://doi.org/10.5281/zenodo.21278863}{Zenodo},
  \href{https://github.com/munuxi/SparseRREF}{GitHub}, 2026.

\bibitem{ASymBoot}
{Amplitude-Lab}, ``{ASymBoot (Automated Symbol Bootstrap)}.'' Computer
  software, \href{https://github.com/Amplitude-Lab/symbology}{GitHub repository
  \texttt{symbology}}, 2026.

\bibitem{Basso:2014pla}
B.~Basso, S.~Caron-Huot, and A.~Sever, {\it {Adjoint BFKL at finite coupling: a
  short-cut from the collinear limit}},  {\em JHEP} {\bf 01} (2015) 027,
  [\href{http://arxiv.org/abs/1407.3766}{{\tt arXiv:1407.3766}}].

\bibitem{Basso:2013vsa}
B.~Basso, A.~Sever, and P.~Vieira, {\it {Spacetime and Flux Tube S-Matrices at
  Finite Coupling for N=4 Supersymmetric Yang-Mills Theory}},  {\em Phys. Rev.
  Lett.} {\bf 111} (2013), no.~9 091602,
  [\href{http://arxiv.org/abs/1303.1396}{{\tt arXiv:1303.1396}}].

\bibitem{Basso:2013aha}
B.~Basso, A.~Sever, and P.~Vieira, {\it {Space-time S-matrix and Flux tube
  S-matrix II. Extracting and Matching Data}},  {\em JHEP} {\bf 01} (2014) 008,
  [\href{http://arxiv.org/abs/1306.2058}{{\tt arXiv:1306.2058}}].

\bibitem{Basso:2014koa}
B.~Basso, A.~Sever, and P.~Vieira, {\it {Space-time S-matrix and Flux-tube
  S-matrix III. The two-particle contributions}},  {\em JHEP} {\bf 08} (2014)
  085, [\href{http://arxiv.org/abs/1402.3307}{{\tt arXiv:1402.3307}}].

\bibitem{he_2026_23065128}
S.~He, J.~Jing, and X.~Li, ``{The Symbols of Six-Gluon Amplitudes through Ten
  Loops}.'' \href{https://doi.org/10.5281/zenodo.23065128}{Zenodo}, 2026.

\bibitem{JointWork}
H.~Cao, K.~Cranmer, L.~J. Dixon, S.~He, J.~Jing, X.~Li, G.~W. Merz,
  J.~Pag{\`e}s, and M.~Wilhelm.
\newblock Joint work, to appear.

\bibitem{Duhr:2011zq}
C.~Duhr, H.~Gangl, and J.~R. Rhodes, {\it {From polygons and symbols to
  polylogarithmic functions}},  {\em JHEP} {\bf 10} (2012) 075,
  [\href{http://arxiv.org/abs/1110.0458}{{\tt arXiv:1110.0458}}].

\bibitem{Goncharov:2005sla}
A.~B. Goncharov, {\it {Galois symmetries of fundamental groupoids and
  noncommutative geometry}},  {\em Duke Math. J.} {\bf 128} (2005) 209,
  [\href{http://arxiv.org/abs/math/0208144}{{\tt math/0208144}}].

\bibitem{Brown:2011ik}
F.~C.~S. Brown, {\it {On the decomposition of motivic multiple zeta values}},
  {\em Adv. Stud. Pure Math.} {\bf 63} (2012) 31--58,
  [\href{http://arxiv.org/abs/1102.1310}{{\tt arXiv:1102.1310}}].

\bibitem{Dixon:2014iba}
L.~J. Dixon and M.~von Hippel, {\it {Bootstrapping an NMHV amplitude through
  three loops}},  {\em JHEP} {\bf 10} (2014) 065,
  [\href{http://arxiv.org/abs/1408.1505}{{\tt arXiv:1408.1505}}].

\bibitem{Dixon:2015iva}
L.~J. Dixon, M.~von Hippel, and A.~J. McLeod, {\it {The four-loop six-gluon
  NMHV ratio function}},  {\em JHEP} {\bf 01} (2016) 053,
  [\href{http://arxiv.org/abs/1509.08127}{{\tt arXiv:1509.08127}}].

\bibitem{ESCAEquivalence}
X.~Li, {\it {Extended Steinmann = Cluster Adjacency}},  to appear.

\bibitem{Dixon:2012yy}
L.~J. Dixon, C.~Duhr, and J.~Pennington, {\it {Single-valued harmonic
  polylogarithms and the multi-Regge limit}},  {\em JHEP} {\bf 10} (2012) 074,
  [\href{http://arxiv.org/abs/1207.0186}{{\tt arXiv:1207.0186}}].

\bibitem{Alday:2010ku}
L.~F. Alday, D.~Gaiotto, J.~Maldacena, A.~Sever, and P.~Vieira, {\it {An
  Operator Product Expansion for Polygonal null Wilson Loops}},  {\em JHEP}
  {\bf 04} (2011) 088, [\href{http://arxiv.org/abs/1006.2788}{{\tt
  arXiv:1006.2788}}].

\bibitem{Basso:2014nra}
B.~Basso, A.~Sever, and P.~Vieira, {\it {Space-time S-matrix and Flux-tube
  S-matrix IV. Gluons and Fusion}},  {\em JHEP} {\bf 09} (2014) 149,
  [\href{http://arxiv.org/abs/1407.1736}{{\tt arXiv:1407.1736}}].

\bibitem{Basso:2015rta}
B.~Basso, J.~Caetano, L.~Cordova, A.~Sever, and P.~Vieira, {\it {OPE for all
  Helicity Amplitudes II. Form Factors and Data Analysis}},  {\em JHEP} {\bf
  12} (2015) 088, [\href{http://arxiv.org/abs/1508.02987}{{\tt
  arXiv:1508.02987}}].

\bibitem{Sever:2020jjx}
A.~Sever, A.~G. Tumanov, and M.~Wilhelm, {\it {Operator Product Expansion for
  Form Factors}},  {\em Phys. Rev. Lett.} {\bf 126} (2021), no.~3 031602,
  [\href{http://arxiv.org/abs/2009.11297}{{\tt arXiv:2009.11297}}].

\bibitem{Sever:2021nsq}
A.~Sever, A.~G. Tumanov, and M.~Wilhelm, {\it {An Operator Product Expansion
  for Form Factors II. Born level}},  {\em JHEP} {\bf 10} (2021) 071,
  [\href{http://arxiv.org/abs/2105.13367}{{\tt arXiv:2105.13367}}].

\bibitem{Sever:2021xga}
A.~Sever, A.~G. Tumanov, and M.~Wilhelm, {\it {An Operator Product Expansion
  for Form Factors III. Finite Coupling and Multi-Particle Contributions}},
  {\em JHEP} {\bf 03} (2022) 128, [\href{http://arxiv.org/abs/2112.10569}{{\tt
  arXiv:2112.10569}}].

\bibitem{Dixon:2024yvq}
L.~J. Dixon and S.~Xin, {\it {A two-loop four-point form factor at function
  level}},  {\em JHEP} {\bf 01} (2025) 012,
  [\href{http://arxiv.org/abs/2411.01571}{{\tt arXiv:2411.01571}}]. [Erratum:
  JHEP 03, 159 (2026)].

\bibitem{He:2026kdq}
S.~He and J.~Liu, {\it {Form Factor Alphabets and Antipodal Duality from
  Cluster Algebras}},  \href{http://arxiv.org/abs/2609.04839}{{\tt
  arXiv:2609.04839}}.

\bibitem{GoodBasis}
H.~Cao, F.~Charton, K.~Cranmer, L.~J. Dixon, G.~W. Merz, J.~Pag{\`e}s, and
  M.~Wilhelm, ``{Building Better Bases for the Amplitude Bootstrap}.''
\newblock To appear.

\bibitem{Bern:2005iz}
Z.~Bern, L.~J. Dixon, and V.~A. Smirnov, {\it {Iteration of planar amplitudes
  in maximally supersymmetric Yang-Mills theory at three loops and beyond}},
  {\em Phys. Rev. D} {\bf 72} (2005) 085001,
  [\href{http://arxiv.org/abs/hep-th/0505205}{{\tt hep-th/0505205}}].

\end{thebibliography}\endgroup

\end{document}